\documentclass[preprint,10pt,nopreprintline]{elsarticle}

\usepackage[margin=1in]{geometry}
\usepackage[utf8]{inputenc}
\usepackage[english]{babel}

\usepackage{graphicx}
\usepackage{graphics}
\usepackage{epsfig}
\usepackage{epstopdf}
\usepackage{xcolor}
\usepackage{soul}

\usepackage{amsmath}
\usepackage{amssymb}
\usepackage{amsfonts}
\usepackage{amsthm}

\usepackage{array}
\usepackage{tabularx}
\usepackage{multirow}
\usepackage{booktabs}
\usepackage{makecell}
\usepackage{threeparttable}

\usepackage{subfigure}
\usepackage{caption}

\usepackage{siunitx}

\usepackage{setspace}
\usepackage{float}
\usepackage{placeins}
\usepackage{lineno}

\usepackage{natbib}
\usepackage[nodots]{numcompress}

\usepackage{acronym}
\usepackage[colorinlistoftodos]{todonotes}

\usepackage{hyperref}
 \hypersetup{
  breaklinks=true,%
  colorlinks=true,%
  linkcolor=blue,anchorcolor=blue,%
  citecolor=blue,filecolor=blue,%
  menucolor=blue,urlcolor=blue,%
  }

\biboptions{sort&compress}
\date{}

\begin{document}

\begin{frontmatter}

\title{Water-Mediated Processing Enables Robust Parahydrophobic Laser-Induced Graphene}

\author{Alaa M. Abdou$^{1,2}$}
\author{Hassan A. Mahmoud$^{1,2}$}
\author{Moaz Kattoah$^{2}$}
\author{Nimer Wehbe$^{3}$}
\author{Valentina E. Musteata$^{3}$}
\author{Yaping Zhang$^{3}$}
\author{Majed A. Alrefae $^{2}$}
\author{Sigurdur T. Thoroddsen$^{2}$}
\author{Gilles Lubineau$^{1,2}$ \corref{cor1}}  

\address{$^1$ Mechanics of Composites For Energy and Mobility Lab, King Abdullah University of Science and Technology (KAUST), Thuwal 23955-6900, Kingdom of Saudi Arabia}
\address{$^2$ Mechanical Engineering Program, Physical Science and Engineering Division, King Abdullah University of Science and Technology (KAUST), Thuwal 23955-6900, Kingdom of Saudi Arabia}
\address{$^3$ Core Laboratories, King Abdullah University of Science and Technology (KAUST), Thuwal 23955-6900, Kingdom of Saudi Arabia}

\cortext[cor1]{Corresponding author. E-mail: gilles.lubineau@kaust.edu.sa , Tel: +966 (12) 808-2983}

\begin{abstract}
Laser-induced graphene (LIG) is conventionally fabricated in air, where laser-processing parameters simultaneously govern electrical properties and surface wettability, limiting their independent optimization. LIG formation in liquid environments remains underexplored. Here, water-mediated laser carbonization of polyimide is employed to produce underwater laser-induced graphene (UW-LIG), a conductive, oxygen-deficient graphenic surface exhibiting robust parahydrophobicity. High-speed imaging reveals transient vapor formation and bubble dynamics, while liquid-confined processing produces a distinctive island--trench morphology, hierarchical roughness, and a marked reduction in surface oxygen content from 17.1 to 1.6~at.\%. UW-LIG exhibits an apparent water contact angle (WCA) of $136 \pm 4^\circ$ and strong droplet adhesion under complete inversion ($180^\circ$ tilt). Remarkably, parahydrophobicity persists across a broad laser-processing window while sheet resistance remains tunable, demonstrating partial decoupling of wetting and electrical responses. The surface also retains its high-adhesion wetting behavior following mechanical loading, thermal treatment, solvent washing, repeated operational cycling, and prolonged ambient storage. Functional demonstrations include selective organic solvent/water separation and electrically heated pinned-droplet microreactors. These findings establish water-mediated laser carbonization as a promising strategy for engineering multifunctional graphenic interfaces.
\end{abstract}

\color{black}

\begin{keyword}
Laser-induced graphene, Underwater laser processing, Wettability, Parahydrophobic, Petal effect, High-speed imaging
\end{keyword}

\end{frontmatter}

\section{Introduction}
\label{Introduction}

Laser processing in liquid environments has emerged as a powerful strategy for engineering surfaces and materials under conditions far from thermodynamic equilibrium \cite{xiao2017external}. Unlike processing in air, the surrounding liquid actively reshapes the laser--matter interaction: it confines the plasma plume and ejecta, restricts oxygen access to the irradiation zone, enhances heat extraction, and sustains transient cavitation bubbles, shock waves, and microjets in the immediate vicinity of the irradiated surface \cite{amendola2013controls,sinibaldi2019laser}. Together, these effects fundamentally alter the thermal, chemical, and mechanical boundary conditions governing material formation, enabling chemical reactions and surface structures that are inaccessible under ambient processing \cite{amendola2013controls, chen2025fast}. Liquid-assisted laser processing has consequently been applied across a broad range of material classes --- metals, ceramics, polymers, and carbon-based materials --- to tailor roughness, porosity, oxidation state, surface energy, and wetting behavior in a single step \cite{altuwirqi2022graphene, zhang2024progress}.

Laser-induced graphene (LIG) is a porous, three-dimensional network of defective, turbostratic graphene produced by direct laser writing on carbon-rich polymers ~\cite{lin2014laser}. By merging synthesis and patterning into a single step, it bypasses the deposition and lithography required for conventional graphene integration \cite{mahmoud2025processing}. Polyimide (PI) is the dominant precursor: its aromatic backbone, thermal stability, and high carbon yield favor efficient laser carbonization ~\cite{movaghgharnezhad2024laser}. Under conventional CO$_2$ laser processing in air, LIG forms through rapid photothermal decomposition, gas release, and carbonization of the PI~\cite{singh2023unraveling,wu2026laser}. Because the hot carbonized surface develops in direct contact with ambient oxygen, air-processed LIG (A-LIG) is typically oxygen-rich, bearing abundant oxygenated surface functionalities~\cite{li2017laser}.

Parahydrophobicity denotes a wetting state combining a high apparent water contact angle (WCA > $120^\circ$) with strong droplet adhesion, reflected in a large contact-angle hysteresis (CAH > $50^\circ$) ~\cite{feng2008petal,chakraborty2019wetting,almonte2022rose}. Rose petals are the archetypal example, retaining strong droplet adhesion despite their high WCA ~\cite{almonte2022rose}. This state arises from a coupling of low-surface-energy chemistry and hierarchical texture: epicuticular waxes promote hydrophobicity, while microscale papillae decorated with nanoscale folds enable partial liquid penetration and strong three-phase contact line (TCL) pinning~\cite{feng2008petal,szczepanski2017recent,chakraborty2019wetting}. Nanoscale chemical heterogeneity --- localized hydrophilic sites --- adds further pinning points within the otherwise hydrophobic surface~\cite{almonte2022rose}. Jin et al.~\cite{jin2016investigation} further showed that trapped air pockets beneath the droplet are discontinuous and randomly distributed, preventing the formation of a continuous air layer and generating localized negative pressure that reinforces droplet adhesion. This high-adhesion, high-contact-angle state is attractive wherever stable droplet localization is required: droplet microreactors and microextractors~\cite{wang20223d}, droplet manipulation and transfer~\cite{nam2022laser}, water harvesting~\cite{guittard2025bioinspired}, guided neural-cell growth~\cite{hernandez2025laser}, and phase-change heat transfer, where controlled bubble nucleation and departure matter~\cite{allred2018enabling}.

Engineering LIG surfaces across the full wettability spectrum - from superhydrophilic to superhydrophobic - has attracted growing interest over the past decade. Strategies pursued to this end span electrowetting \cite{deshmukh2021polarity}, surface grafting \cite{wang2021multifunctional}, chemical post-processing \cite{wang2024asymmetrically}, and lasing of fluorinated precursors \cite{nam2022laser,sohn2025bacterial}. LIG wettability can also be tuned by adjusting a wide range of laser-processing parameters, including laser power ~\cite{tittle2018robust, liu2025laser}, scanning speed ~\cite{wang2024green}, scan line density ~\cite{nam2022laser}, defocus distance ~\cite{wang2021multifunctional}, and number of laser passes ~\cite{sahaluddin2026spatially,lee2025rose}. Parameter-based wettability tuning, however, remains inherently constrained. The processing window required to achieve a targeted wetting state is often narrow, and key properties such as wettability, electrical conductivity, and electrochemical activity are difficult to optimize independently, as they are governed by the same laser-induced changes in morphology, chemistry, and graphenic structure. Low-DPI processing illustrates this trade-off: although it can produce parahydrophobic LIG surfaces, it also increases electrical resistance and slows electrochemical redox kinetics ~\cite{nasser2020laser}. Reproducibility is another major challenge, as the wetting state is sensitive to variations in laser output, beam profile, focusing conditions, and scan dynamics. This is particularly pronounced for CO$_2$ laser systems, where power drift and system-to-system variability can prevent processing conditions optimized on one instrument from being directly transferred to another, limiting practical deployment.

Controlling the irradiation environment during laser processing is another practical route for tuning LIG wettability. Pioneering work by Li et al. \cite{li2017laser} established that ambient air lasing produces hydrophilic LIG, while argon or hydrogen atmospheres shift the surface to superhydrophobic --- a transition driven by the reduction of oxygen-containing surface groups under inert conditions. Dallinger et al. \cite{dallinger2023different} later demonstrated a more accessible implementation: by purging nitrogen locally during lasing to displace ambient oxygen, wettability could be tuned continuously without sealed chambers. Nevertheless, both strategies impose non-trivial experimental requirements, as controlled gas delivery and flow management add cost and complexity \cite{pinheiro2024direct}. Orthogonal to atmospheric control, Zhang et al. \cite{zhang2025rapidly} recently reported that magnetic-field-assisted ultrafast laser-induced plasma can generate superhydrophobic LIG surfaces, suggesting that alternative, simpler environmental control strategies may offer complementary routes to wettability engineering.

Here, we investigate underwater laser-induced graphene (UW-LIG), produced by direct CO$_2$-laser carbonization of PI submerged under a thin layer of water. We systematically investigate how liquid confinement modifies the laser-processing environment, surface morphology, graphenic structure, surface chemistry, and wetting behavior. High-speed imaging resolves the transient vapor and bubble dynamics during processing, while complementary structural, chemical, and morphological characterization establishes the resulting structure--property relationships. We then examine the robustness of the wetting state across different laser-processing parameters and under mechanical, solvent, water-immersion, and long-term storage conditions. Finally, we demonstrate the functional utility of UW-LIG through gravity-driven dichloromethane (DCM)/water separation and pinned-droplet microreactors, including electrically assisted thermal control. Together, these results establish water confinement as a practical processing environment for engineering conductive LIG surfaces with robust high-adhesion water repellency.
\section{Results and discussion}
\label{Results}

\subsection{Mechanism of Underwater laser-induced Graphene Formation}
\label{mechanism}

\begin{figure}[H]
    \centering
    \includegraphics[width=1 \linewidth]{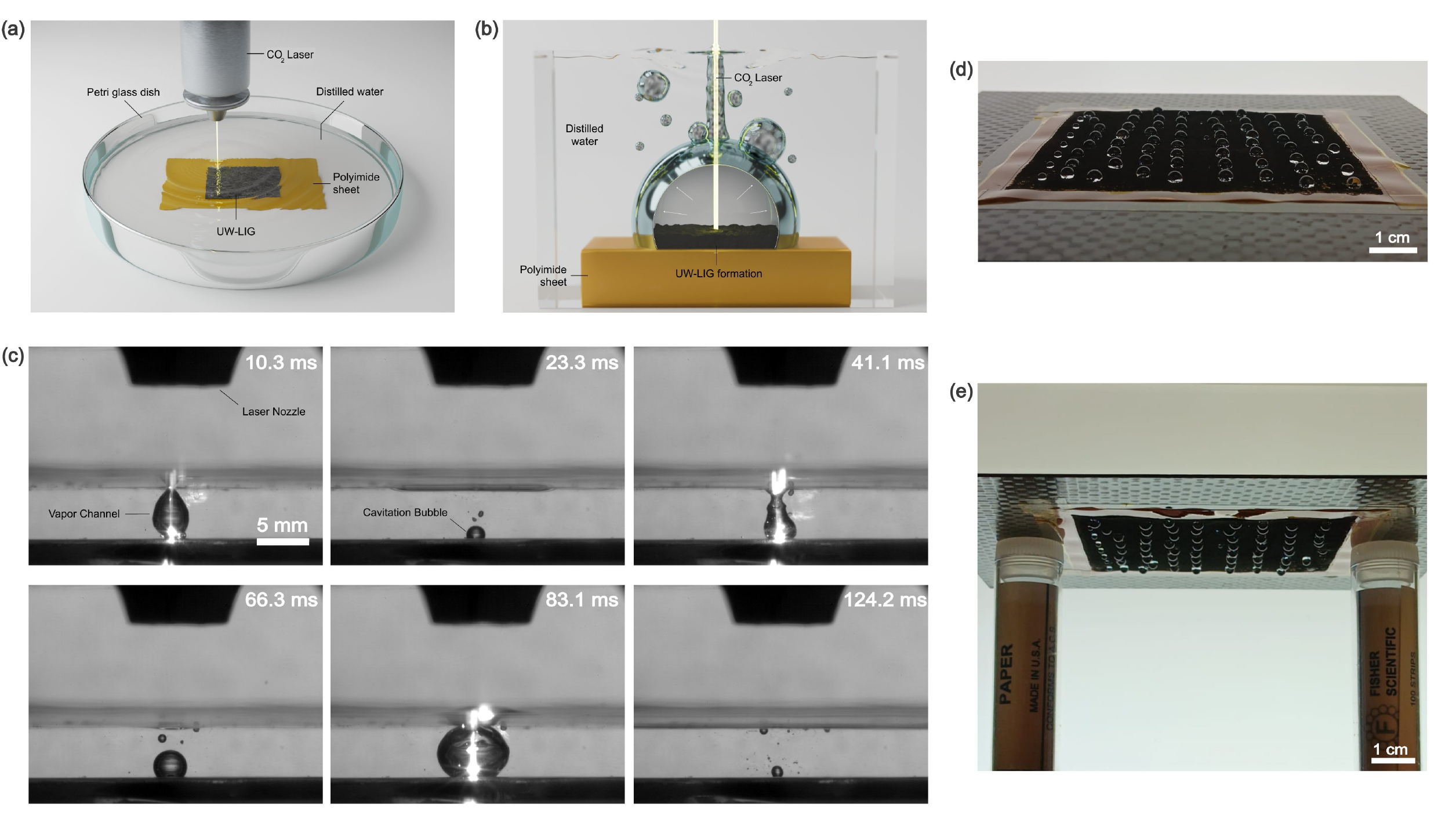}   
    \caption{
Overview of underwater laser-induced graphene (UW-LIG) fabrication, formation dynamics, and surface functionality. 
\textbf{(a)} CO$_2$ laser writing of UW-LIG on a PI sheet submerged under deionized (DI) water. 
\textbf{(b)} Schematic of localized UW-LIG formation under liquid confinement, accompanied by transient bubble activity. 
\textbf{(c)} High-speed image sequence showing bubble nucleation, growth, collapse, and ejection during underwater laser writing. 
\textbf{(d)} Large-area patterned UW-LIG surface ($7.5 \times 7.5~\mathrm{cm^2}$) showing stable arrays of discrete, pinned water droplets.
\textbf{(e)} Inverted view of the same patterned UW-LIG surface shown in (d), demonstrating parahydrophobic behavior. 
}
    \label{intro}
\end{figure}

Figure \ref{intro} introduces the UW-LIG concept and the formation mechanism of the resulting material. In this process, a PI sheet is submerged under a thin DI water layer (thickness $\approx 3\,\mathrm{mm}$) and irradiated using a CO$_2$ laser (Figure \ref{intro}a, Video S1). Unlike conventional air processing, underwater lasing occurs within a dynamic liquid-confined environment, captured using high-speed imaging (Figure~\ref{intro}c, Figure S1). During irradiation, the incident CO$_2$ beam (wavelength of $\sim 10.6~\mu\mathrm{m}$) undergoes initial attenuation by the overlying water column because water has very high mid-infrared absorptivity at this wavelength \cite{hale1973optical}. However, rapid interfacial heating nucleates a localized vapor pocket that establishes a transient optical channel to the substrate \cite{mueller1992laser}. Once formed, this vapor channel enables efficient beam coupling into the PI, initiating photothermal decomposition and the concurrent release of gaseous pyrolysis products (Figure \ref{intro}b). 

The coalescence of pyrolysis gases and water vapor drives the nucleation and growth of a cavitation bubble \cite{de2013cavitation} that pins preferentially to the nascent UW-LIG scaffold (Figure \ref{intro}b). The pinned cavitation bubble undergoes repeated expansion--collapse cycles (Video S2), which can generate impulsive microjets and shock waves \cite{sinibaldi2019laser}. These disturbances mechanically perturb the still-soft carbonizing layer and can imprint the characteristic surface undulations observed in UW-LIG. Furthermore, the oscillating bubble--water interface acts as a dynamic optical element, imposing spatiotemporal fluence redistribution that breaks the track continuity otherwise characteristic of A-LIG \cite{lazic2012laser}.

The surrounding liquid confines the nascent plasma plume and ejecta, simultaneously elevating local pressure \cite{fabbro1990physical,rondepierre2021review} and enabling rapid thermal quenching \cite{shao2022research}, while shielding the interaction zone from the ambient atmosphere \cite{zeng2012nanomaterials} and promoting \textit{in-situ} redeposition of ablated species \cite{de2013cavitation}. The strong heat extraction by water imposes rapid quenching and large thermal gradients, favoring stress-relief cracking and the emergence of laterally segmented ``islands'' separated by trench-like boundaries (Figure \ref{sem}a). Collectively, these coupled optomechanical, thermochemical, and hydrodynamic processes constitute the mechanistic origin of the distinctive UW-LIG microstructure and surface chemistry.

The resulting UW-LIG surface supports discrete pinned droplets over large areas --- here demonstrated on a $7.5 \times 7.5~\mathrm{cm^2}$ sample (Figure \ref{intro}d). The UW-LIG surface maintains strong droplet adhesion even upon full inversion to 180$^\circ$ (Figure \ref{intro}e, Video S3), confirming its parahydrophobic character. These characteristics, combined with low oxygen content, tunable conductivity, multiscale roughness, surface cleanability, and a broad processing window, position UW-LIG as a liquid-confined scalable graphenic interface with a uniquely coupled set of functional properties, detailed in the subsections that follow.

\subsection{Characterization of Underwater Laser-induced Graphene}
\label{characterization}

\begin{figure}[H]
    \centering
    \includegraphics[width=1 \linewidth]{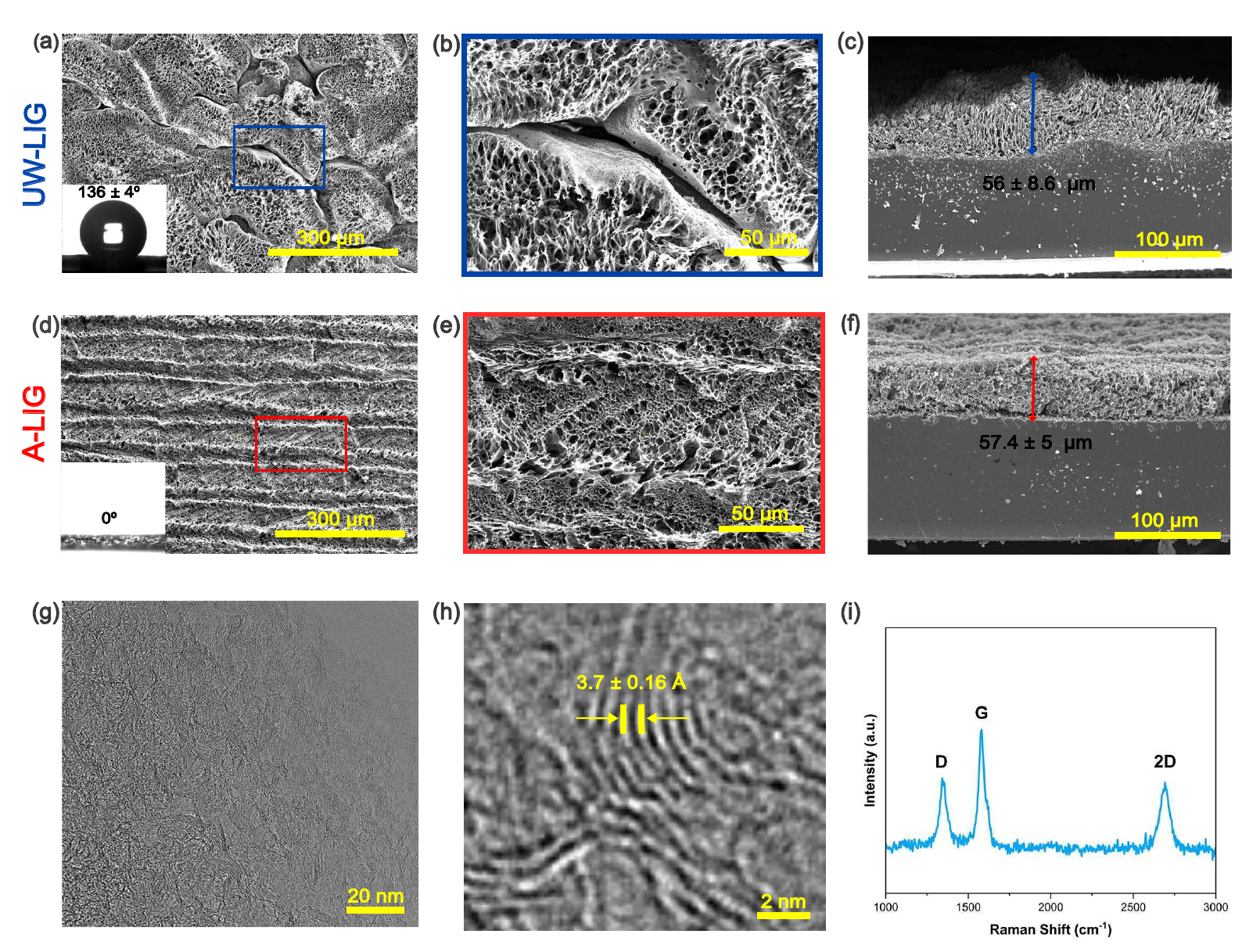}   
    \caption{
Morphological and structural characterization of UW-LIG. 
\textbf{(a)} Low-magnification SEM image of UW-LIG showing a hierarchical, island-like surface morphology with high WCA $(\theta = 136 \pm 4^\circ)$, as indicated by the inset water-droplet image. 
\textbf{(b)} Higher-magnification SEM image of the highlighted region in (a).
\textbf{(c)} Cross-sectional image of UW-LIG on PI.
\textbf{(d)} Low-magnification SEM image of A-LIG, exhibiting a more directionally aligned morphology following the laser scan tracks. The inset shows complete water spreading, confirming superhydrophilicity with $\theta \approx 0^\circ$.
\textbf{(e)} Higher-magnification SEM image of the highlighted region in (d).
\textbf{(f)} Cross-sectional image of A-LIG.
\textbf{(g)} TEM image of UW-LIG. 
\textbf{(h)} HRTEM image of UW-LIG.
\textbf{(i)} Raman spectrum of UW-LIG.
}
    \label{sem}
\end{figure}

UW-LIG exhibits a surface morphology distinct from that of A-LIG, as revealed by scanning electron microscopy (SEM) (Figure \ref{sem}). A-LIG displays a directionally aligned, laterally continuous texture \mbox{characteristic} of ambient laser carbonization, while UW-LIG presents a patchy, heterogeneous microstructure composed of irregular graphenic islands separated by trench-like boundaries (Figure \ref{sem}b). This island--trench morphology is consistent with the liquid-confined processing mechanism described in section \ref{mechanism} (Figure \ref{intro}). The wetting behavior differs markedly between the two samples, as highlighted by the WCA insets in Figure \ref{sem}a,d: UW-LIG exhibits a high static WCA of $\theta = 136 \pm 4^\circ$, consistent with its parahydrophobic character, whereas A-LIG is superhydrophilic ($\theta = 0^\circ$).

Cross-sectional SEM reveals that underwater laser processing produces a more spatially heterogeneous graphenic layer than A-LIG. Although the two exhibit comparable average layer thicknesses ($56 \pm 8.6~\mu\mathrm{m}$ for UW-LIG versus $57.4 \pm 5~\mu\mathrm{m}$ for A-LIG), UW-LIG shows markedly greater thickness variation and a less planar LIG/PI interface, indicating a more heterogeneous graphitization front (Figure~\ref{sem}c,f). Such heterogeneity is consistent with previous reports showing that the morphology and thickness of LIG are highly sensitive to laser processing conditions and interfacial heat transfer during PI carbonization~\cite{liu2022effects}. In UW-LIG, the surrounding water is expected to further modify the local thermal boundary condition through liquid confinement and rapid heat extraction~\cite{shao2022research}. Despite this morphological restructuring, UW-LIG retains the highly porous architecture characteristic of LIG (Figure \ref{sem}b,e). Unlike laser processing under inert atmospheres, which can substantially reduce the Brunauer--Emmett--Teller (BET) surface area \cite{mamleyev2019laser}, underwater processing preserves a comparable high-surface-area porous network ($162$ vs.\ $157~\mathrm{m^2~g^{-1}}$ for UW-LIG and A-LIG, respectively) while increasing the mean pore diameter, indicating a shift toward a coarser mesoporous architecture (Figure S2, Table S1)

To determine whether the island--trench morphology is confined to the surface or extends into the bulk of the carbonized layer, focused ion beam (FIB) cross-sections were obtained on two representative UW-LIG regions: inside a trench-like boundary and in the adjacent porous domain (Figure S3). The trench region exhibits a denser, less porous morphology, whereas the adjacent porous domain shows a more developed open-pore carbon framework with interconnected microvoids and folded graphenic walls. In both regions, the porosity decreases toward the underlying PI substrate, consistent with the expected through-thickness thermal gradient during laser-induced carbonization \cite{dreimol2022sustainable}. The locally reduced porosity within trench regions is attributed to rapid thermal quenching by the surrounding water, which may arrest pore development before the carbon network fully evolves. Notably, the open trench-like boundaries provide additional hierarchical features that may contribute to the wetting behavior discussed in Section \ref{Parahydrophobicity}.

Transmission electron microscopy (TEM) confirms the graphenic nature of the UW-LIG network at the nanoscale. Low-magnification TEM imaging reveals thin, extensively wrinkled carbon sheets with nanoscale folds and ripples (Figure \ref{sem}g), consistent with a turbostratic stacked graphene morphology. High-resolution TEM (HRTEM) imaging reveals locally ordered graphenic domains characterized by curved, discontinuous, and misaligned lattice fringes (Figure~\ref{sem}h). Analysis of 14 selected HRTEM regions yielded an average interlayer spacing of $3.70 \pm 0.16~\text{\AA}$, attributed to the (002) planes of graphenic carbon. This value exceeds that of AB-stacked crystalline graphite ($d_{002} \approx 3.35~\text{\AA}$)~\cite{kokmat2023growth} and is consistent with the expanded interlayer spacings reported for laser-induced graphene~\cite{lin2014laser,vojnovic2025pulse}. Together with the curved and discontinuous lattice fringes, this expanded spacing suggests turbostratic stacking disorder arising from rapid, nonequilibrium carbonization. In UW-LIG, water-assisted thermal quenching may further hinder structural rearrangement, limiting the formation of well-ordered graphitic stacks.

Raman spectroscopy corroborates the graphenic character of UW-LIG (Figure~\ref{sem}i). The spectrum displays the characteristic D, G, and 2D bands associated with LIG. The prominent G band reflects the formation of \textit{sp}\textsuperscript{2}-hybridized carbon domains, while the D band indicates defects, edge sites, and finite crystalline domain sizes within the laser-carbonized network ~\cite{lin2014laser}. The $D/G$ ratio of 0.84 indicates a moderate defect density consistent with finite graphenic crystallite sizes and edge-site contributions, while the $2D/G$ ratio of 0.82 supports the formation of turbostratic stacked graphenic carbon. Spatial Raman mapping further reveals local heterogeneity in the Raman response, suggesting nonuniform graphenic ordering across the UW-LIG surface (Figure S4). This spatial heterogeneity is consistent with nonuniform carbonization under the dynamic liquid-confined processing conditions and may reflect local variations in carbonization, defect distribution, and stacking before the graphenic network fully relaxes.

\subsection{Unveiling the Parahydrophobicity of Underwater Laser-induced Graphene}
\label{Parahydrophobicity}

\begin{figure}[H]
    \centering
    \includegraphics[width=1 \linewidth]{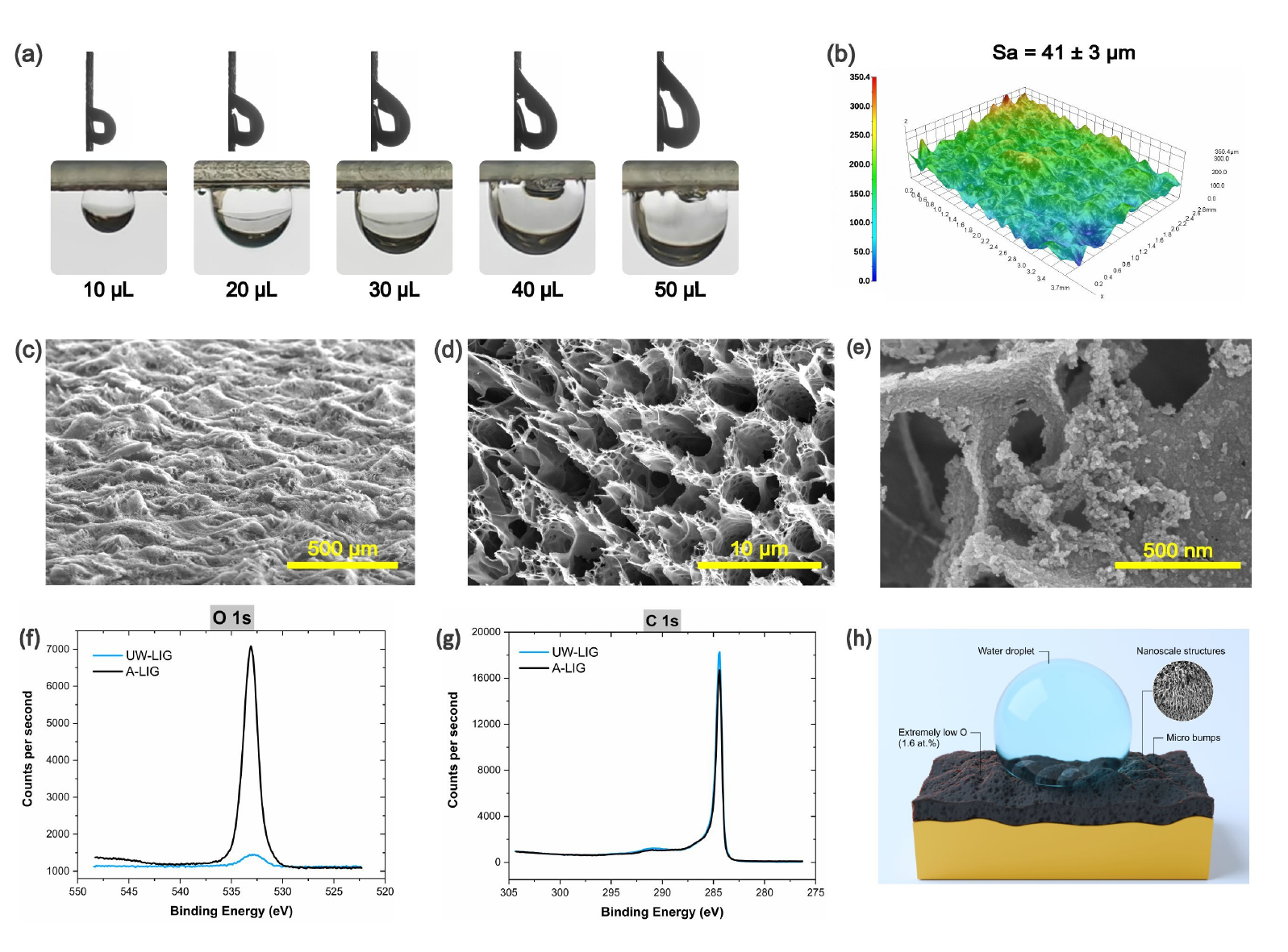}   
   \caption{
Parahydrophobic wetting behavior, surface topography, and surface chemistry of UW-LIG. 
\textbf{(a)} Inverted water-droplet retention on UW-LIG, showing stable adhesion of droplets up to 50~$\mu$L. 
\textbf{(b)} Three-dimensional surface topography map of UW-LIG.
\textbf{(c)} Tilted SEM image showing the rough UW-LIG surface with pronounced hills and valleys. 
\textbf{(d)} High-magnification SEM image showing micrometer-scale roughness features. 
\textbf{(e)} Magnified SEM image showing nanoscale graphenic structures. 
\textbf{(f,g)} XPS spectra showing the carbon-rich and oxygen-deficient surface chemistry of UW-LIG after underwater processing.
\textbf{(h)} Proposed wetting mechanism of UW-LIG. The water droplet is supported by a hierarchically rough porous graphenic surface containing microscale bumps and nanoscale textural features. This multiscale morphology, together with the carbon-rich low-oxygen surface chemistry, promotes a high WCA while maintaining strong contact-line pinning and droplet adhesion.}
    \label{para}
\end{figure}

 Figure~\ref{para}a demonstrates the high-adhesion parahydrophobic nature of UW-LIG. The surface exhibits a high apparent static WCA of $136 \pm 4^\circ$ (inset in Figure \ref{sem}a) together with a large CAH of $128 \pm 4^\circ$. Under complete inversion, UW-LIG retains water droplets with volumes up to $50~\mu\mathrm{L}$ through a 300-min observation period. The ability to sustain the gravitational load of the inverted droplet indicates strong TCL pinning. Video S4 shows a droplet pull-off test on UW-LIG. A water droplet on a syringe needle is brought into contact with the UW-LIG surface and then withdrawn. Instead of detaching with the needle, the droplet remains pinned to the UW-LIG surface, forming an elongated liquid bridge --- directly demonstrating strong adhesion. 
 
The wetting response of UW-LIG arises from a coupled topographical--chemical mechanism. The tilted SEM image in Figure~\ref{para}c reveals a wavy, ridge-like surface morphology with pronounced valleys and protrusions. This microscale roughness was further quantified by topographic mapping, which yielded an areal arithmetic mean height, \(S_a\), of \(41 \pm 3~\mu\mathrm{m}\) (Figure~\ref{para}b). Higher-magnification imaging (Figure~\ref{para}d) reveals an interconnected foam-like architecture composed of thin graphenic fibrils, curled pore rims, and folded ligaments surrounding irregular open pores. At the nanoscale, Figure~\ref{para}e shows that the graphenic ligaments and pore walls are decorated with carbonaceous asperities, generating a secondary level of texture superimposed on the larger open-cell porous architecture. This multiscale morphology reduces continuous solid--liquid contact and helps sustain a high WCA.

In UW-LIG, the strong droplet adhesion originates from several forms of contact-line anchoring. The multiscale morphology --- graphenic fibrils, pore rims, folds, trenches, and nanoscale asperities --- creates a dense population of TCL pinning sites \cite{almonte2022rose,butt2022contact}. The contact line therefore follows a tortuous, spatially continuous path over the textured surface, increasing its effective length relative to the apparent droplet perimeter and engaging more pinning sites per unit length. As the droplet edge advances or recedes, these sites act as local energy barriers that force the line to move by intermittent stick--slip depinning rather than smooth translation, giving rise to large CAH and strong lateral retention \cite{schaffer2000contact,butt2022contact}. 

The porous and trench-containing UW-LIG architecture (Figure~\ref{sem}b) may also contribute to droplet adhesion through capillary effects, analogous to the high-adhesion porous nanopore arrays reported by Lai et al.~\cite{lai2009designing}. Partial liquid penetration into the upper porous--fibrillar texture may generate curved liquid--air menisci within pores, trenches, and constricted cavities. According to the Young--Laplace relation, the curvature of these menisci produces a pressure difference across the liquid--air interface. During contact-line recession or droplet detachment, deformation of the pinned menisci may provide additional resistance to droplet removal~\cite{vogel2010capillarity}.

Beyond topography, the surface chemistry of UW-LIG plays a critical role in enabling its parahydrophobic response. High-resolution C~1s, N~1s, and O~1s X-ray photoelectron spectroscopy (XPS) spectra were collected for UW-LIG and A-LIG samples, and the corresponding surface atomic percentages are summarized in Table \ref{tab:elemental_composition}. The analysis shows that underwater lasing strongly reduces the oxygen content from 17.1~at.\% in A-LIG to 1.6~at.\% in UW-LIG (Figure \ref{para}f), while the carbon content increases from 82.1~at.\% to 98~at.\% (Figure \ref{para}g). Detailed XPS peak fitting is provided in the Supporting Information (Figure S5 and Table S2). This oxygen-deficient, carbon-rich surface can be attributed to the liquid-confined processing environment during underwater lasing. In contrast to air processing, the hot carbonization zone is not directly exposed to atmospheric oxygen. Instead, the surrounding water layer limits oxygen availability, confines the pyrolysis environment, and rapidly extracts heat from the newly formed carbon network. These effects suppress oxidative functionalization and favor the formation of a low-oxygen UW-LIG surface.

The strongly reduced oxygen content is consistent with a lower affinity of the carbon surface for water and likely contributes to the high WCA. In parallel, the hydrophilic oxygenated groups, such as carboxyl and hydroxyl species, act as discrete chemical heterogeneities that locally anchor the receding contact line \cite{han2022laser, almonte2022rose}, a mechanism consistent with the theoretical framework of Joanny and de Gennes \cite{joanny1984model}.

On the other hand, A-LIG is superhydrophilic (Figure \ref{sem}d). The oxygen-rich surface chemistry of A-LIG is consistent with oxidative functionalization during laser processing in the presence of ambient oxygen and moisture. During laser irradiation, the transient high-temperature plasma zone ($T > 2500$\,K) \cite{singh2023unraveling} promotes the incorporation of oxygen at newly formed graphene edge sites and structural defects~\cite{lin2014laser}, yielding a surface decorated with a high density of hydrogen-bond donor groups. The resulting surface free energy is sufficiently large that the Young contact angle $\theta_Y$ falls below $90^\circ$, placing A-LIG in the hydrophilic regime. The surface energy is defined by the balance 
of interfacial tensions at the TCL~\cite{szczepanski2017recent}:

\begin{equation}
    \cos\theta_Y = \frac{\gamma_{SV} - \gamma_{SL}}{\gamma_{LV}}
    \label{eq:young}
\end{equation}

\noindent where $\gamma_{SV}$, $\gamma_{SL}$, and $\gamma_{LV}$ denote the solid--vapour, solid--liquid, and liquid--vapour interfacial tensions, respectively. On a rough surface, the apparent WCA departs from $\theta_Y$ according to the Wenzel relation~\cite{wenzel1936resistance}:

\begin{equation}
    \cos\theta_W = r\cos\theta_Y
    \label{eq:wenzel}
\end{equation}

\noindent where $\theta_W$ is the Wenzel contact angle, measured when the liquid fully infiltrates the surface texture with no trapped air beneath the droplet, and $r \geq 1$ is the roughness factor, defined as the ratio of true surface area $A_\text{true}$ to projected geometric area $A_\text{proj}$. Since $\cos\theta_Y > 0$ for any hydrophilic surface, Eq.~\ref{eq:wenzel} shows that increasing roughness ($r > 1$) drives $\theta_W$ further below $\theta_Y$, amplifying wettability rather than suppressing it. The porous, rough morphology of A-LIG (Figure S6), therefore, acts to enhance hydrophilicity.

\begin{table}[ht]
\captionsetup{skip=12pt}
\caption{Elemental composition (at.\%) of A-LIG and UW-LIG.}
\label{tab:elemental_composition}
\centering
\begin{tabular}{lccc}
\hline
Lasing Environment & C & N & O \\
\hline
Air & 82.1 & 0.8 & 17.1 \\
Water & 98.0 & 0.5 & 1.6 \\
\hline
\end{tabular}
\end{table}

\subsection{Process-Tolerant and Durable Parahydrophobicity of Underwater Laser-induced Graphene}
\label{Parameter-Independent}

In air-processed LIG, the carbonization zone is directly exposed to atmospheric oxygen, which tightly couples wetting behavior, surface morphology, and electrical performance --- a change in laser fluence typically perturbs all three simultaneously, resulting in a narrow and constrained processing window \cite{chen2022one,lee2025rose,liu2025laser,chen2021tuning}. However, UW-LIG exhibits a pronounced separation between the sensitivities of wetting and electrical responses: the liquid-confined processing environment stabilizes the parahydrophobic wetting state across a broad range of laser parameters, while the electrical properties remain tunable through the same parameter space. 

\begin{figure}[H]
    \centering
    \includegraphics[width=1 \linewidth]{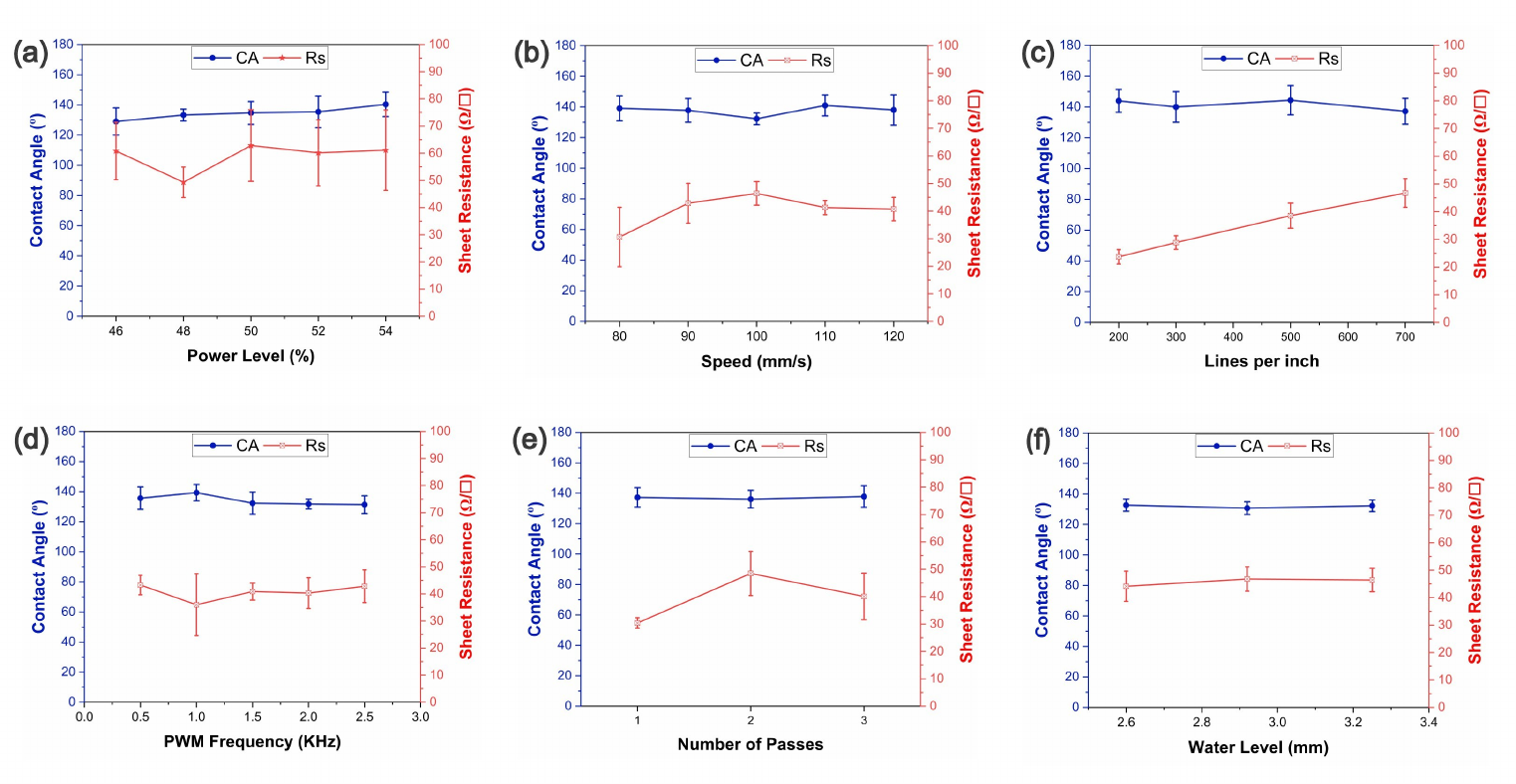}   
    \caption{
Process-tolerant parahydrophobicity and tunable conductivity of UW-LIG. Contact angle and sheet resistance are plotted as a function of \textbf{(a)} laser power, \textbf{(b)} scan speed, \textbf{(c)} line density, \textbf{(d)} PWM frequency, \textbf{(e)} number of passes, and \textbf{(f)} water level. Throughout the entire processing window, UW-LIG maintains a high WCA and strong droplet pinning under full inversion, demonstrating robust parahydrophobicity across varied laser and liquid-processing conditions. On the other hand, the sheet resistance remains sensitive to processing parameters, enabling electrical tunability while retaining the high-adhesion wetting state.
}
    \label{window}
\end{figure}

Figure~\ref{window} summarizes the effects of laser power, scan speed, line density, pulse width modulation (PWM) frequency, number of passes, and water level on the WCA and sheet resistance of UW-LIG. Across all investigated conditions, UW-LIG maintains a high WCA, typically between 130$^\circ$ and 145$^\circ$, with droplets remaining pinned even upon full inversion to 180$^\circ$ (Figure \ref{intro}e). Hence, the parahydrophobicity of UW-LIG is confirmed with a high-adhesion wetting state across a wide processing window rather than confined to a single optimized condition. By contrast, the sheet resistance responds more sensitively to processing parameters, reflecting changes in the continuity, overlap, and structural organization of the conductive graphenic network. This decoupling between wetting behavior and electrical properties is a practical advantage: it allows the high-adhesion surface state to be preserved while tuning conductivity, expanding the design space for multifunctional applications such as droplet-manipulation platforms and biointerfaces ~\cite{hernandez2025laser}.

Among the examined processing parameters, line density produces the clearest change in the electrical response, with higher line density leading to increased sheet resistance. Additional experiments over 200--700 lines per inch show that this increase is accompanied by progressive changes in the island--trench morphology and graphenic structure, including greater track overlap (Figure S7). In contrast, the oxygen content remains close to $\sim 1~\mathrm{at.\%}$ and the WCA remains high across the same range. These results indicate that line density mainly alters the continuity and structural organization of the conductive network, whereas the oxygen-deficient surface chemistry and parahydrophobic wetting state remain comparatively insensitive to this parameter.

We evaluated the stability of this wetting state under mechanical, environmental, thermal, and solvent exposure conditions (Figure S8). UW-LIG retained its high apparent WCA after Scotch-tape peeling, 24~h water immersion, sandpaper abrasion, cyclic tensile loading, and Joule heating at \SI{150}{\degreeCelsius} for 1~h, while the water droplets remained pinned even after full inversion. Unlike previously reported parahydrophobic LIG surfaces, which lose their high-adhesion wetting state after mild solvent exposure ~\cite{han2022laser}, UW-LIG withstood washing with ethanol, methanol, acetone, and 2-propanol with no loss of parahydrophobic character. In addition, after 20 repeated cycles consisting of Joule heating at \SI{80}{\degreeCelsius} for 5~min, methanol washing, drying, and droplet-retention testing, water droplets remained pinned under complete inversion, confirming UW-LIG operational robustness.

The structural and chemical stability of UW-LIG after solvent washing was examined by SEM and XPS. Post-exposure SEM imaging and XPS analysis confirm that the porous surface morphology is largely preserved, with only a moderate increase in oxygen content from 1.6 to 3.74~at.\% (Figure S9), insufficient to shift the surface toward hydrophilicity. Taken together, these results establish that the parahydrophobicity of UW-LIG is not a transient surface state but an intrinsic property rooted in its water-mediated morphology and oxygen-deficient chemistry --- one that survives solvent cleaning and is therefore compatible with practical handling and reuse.

 Long-term storage tests further demonstrate the stability of the UW-LIG wetting state. After storage in ambient air for four months, UW-LIG retained its parahydrophobic behavior, with a high WCA and strong droplet adhesion (Figure S10). This indicates that the high-contact-angle/high-adhesion state is not a transient effect of freshly prepared UW-LIG, but a stable surface property that persists under ambient conditions. The reproducibility of the UW-LIG wetting state was further confirmed over 10 independent fabrication runs, where all samples exhibit high WCA and no sliding upon inversion by $180^\circ$ (Figure S11). Table S4 provides a qualitative comparison between UW-LIG and previously reported parahydrophobic LIG surfaces on PI. While a recent study ~\cite{lee2025rose} described rose-petal-like adhesion as previously unexplored in LIG systems, related parahydrophobic behavior had already been demonstrated by other LIG studies \cite{tittle2018robust,nasser2020laser, nam2022laser, han2022laser}. The comparison shows that UW-LIG combines processing-window robustness, a continuous conductive LIG area, and high retained droplet volume, while maintaining competitive WCA. Beyond LIG, conductive parahydrophobic surfaces have also been produced by electropolymerizing functional conducting polymers onto pre-existing conductive substrates~\cite{thiam2018parahydrophobic}. This approach requires monomer synthesis, a conductive substrate, and electrochemical deposition, making it more complex than the direct laser fabrication of UW-LIG.

\subsection{Demonstrations of Underwater Laser-induced Graphene}
\label{Demo}

\begin{figure}[H]
    \centering
    \includegraphics[width=0.9 \linewidth]{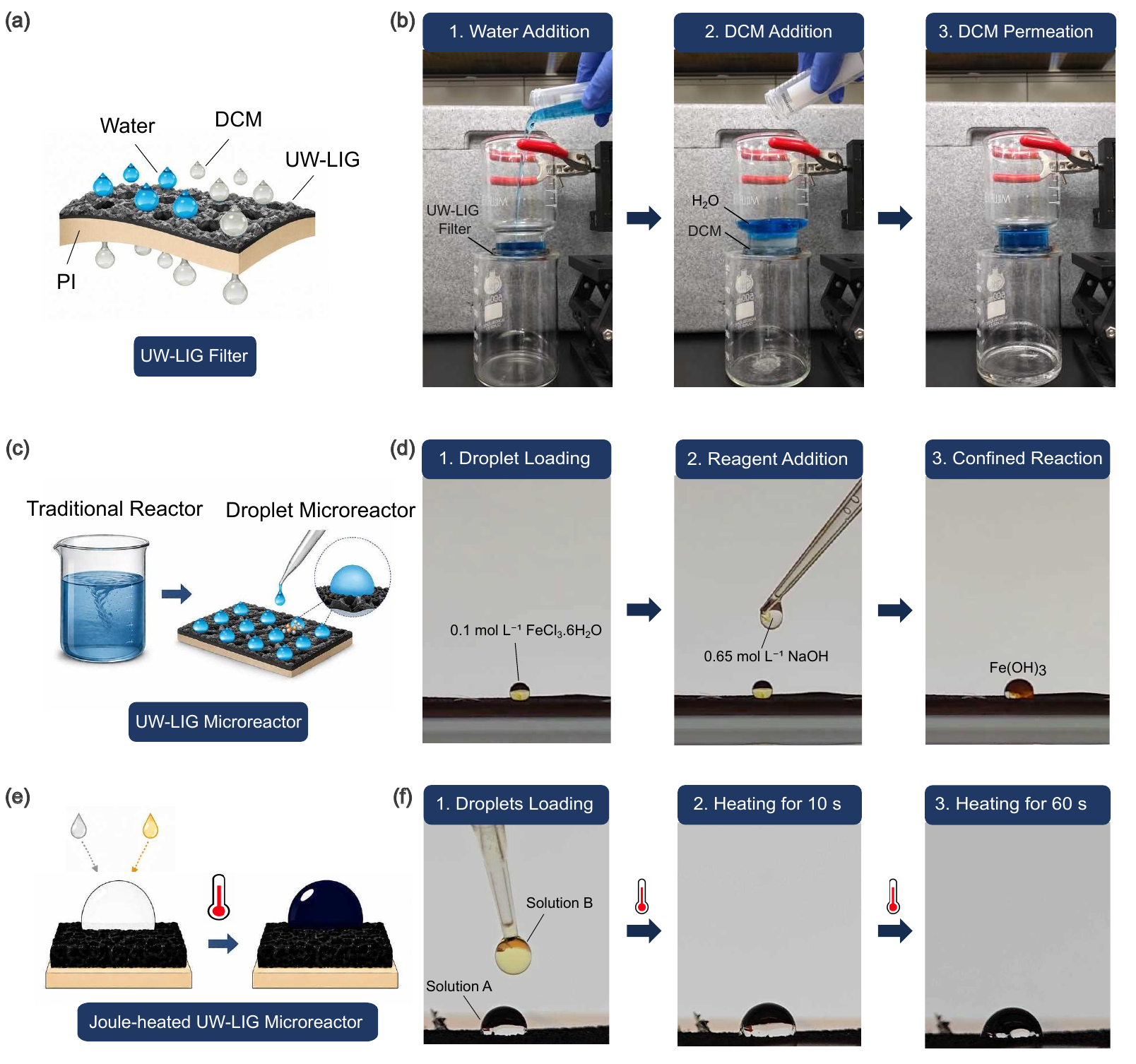}   
    \caption{ Functional demonstrations of UW-LIG as a parahydrophobic graphenic interface for liquid separation and droplet microreactors. 
\textbf{(a)} Schematic of the UW-LIG filter, where the parahydrophobic UW-LIG surface retains water while allowing DCM to pass through the perforated structure. 
\textbf{(b)} Solvent/water separation demonstration using the UW-LIG filter. Water is first added to the upper container, followed by DCM. Only DCM passes through the gravity-driven filter, while water remains retained above the UW-LIG surface. 
\textbf{(c)} Schematic comparison between a conventional bulk reactor and a UW-LIG droplet microreactor, where pinned droplets can be localized as discrete reaction compartments. 
\textbf{(d)} Droplet-confined reaction on UW-LIG. A droplet of $0.1~\mathrm{mol\,L^{-1}}$ FeCl$_3\cdot$6H$_2$O is loaded onto the UW-LIG surface, followed by addition of $0.65~\mathrm{mol\,L^{-1}}$ NaOH, producing confined Fe(OH)$_3$ within the pinned droplet.
\textbf{(e)} Schematic of the heated UW-LIG microreactor, where a pinned starch--iodine clock-type droplet is locally heated from the conductive UW-LIG substrate, leading to formation of the blue starch--iodine complex. 
\textbf{(f)} Thermally accelerated pinned-droplet reaction on UW-LIG. A droplet of Solution A containing ascorbic acid and starch is first deposited on the UW-LIG surface, followed by the addition of Solution B containing hydrogen peroxide and iodine solution. Upon joule heating, the initially pale droplet progressively develops the characteristic dark blue starch--iodine complex, demonstrating localized thermal control of a low-volume droplet reaction.}
    \label{demos}
\end{figure}

To demonstrate the functional value of UW-LIG, two proof-of-concept applications were explored: gravity-driven organic solvent/water separation and droplet-based microreactor operation (Figure~\ref{demos}). These demonstrations were selected to highlight two complementary capabilities of UW-LIG: its ability to control macroscopic liquid transport through a patterned porous interface and to localize small-volume droplets on a conductive graphenic surface. 

First, a UW-LIG filter was fabricated through a two-step laser process. An array of holes was first laser-drilled through the PI substrate in air, then the surrounding surface was converted into UW-LIG, producing a parahydrophobic carbon coating around the perforated region (Figure \ref{demos}a). The laser parameters used for the two-step fabrication process are listed in Table S5. The SEM images (Figure S12) of the laser-drilled holes confirm the formation of elliptical openings caused by the laser motion, with a major diameter of approximately $250~\mu\mathrm{m}$ and a minor diameter of approximately $120~\mu\mathrm{m}$. The filter was then used for solvent/water separation using DCM and water as model liquids (Figure 5b). After water and DCM were added to the upper container, only DCM passed through the UW-LIG filter, while water remained above the surface. The separation process is shown in Video S5. 

The selective liquid transport through the UW-LIG filter can be rationalized by the liquid intrusion pressure, \(\Delta P\), defined as the minimum pressure required for a liquid to enter a pore. Based on the Laplace pressure relation (Equation \ref{eq:intrusion_pressure}), \(\Delta P\) can be expressed as~\cite{xiong2024laser,liu2006pressure}:
\begin{equation}
\Delta P = -\frac{l\gamma\cos\theta}{A}
\label{eq:intrusion_pressure}
\end{equation}
where \(\gamma\) is the liquid surface tension, \(\theta\) is the liquid CA on the filter surface, \(l\) is the pore perimeter, and \(A\) is the pore area.

For water on UW-LIG, $\theta_\mathrm{w} > 90^\circ$, so $\cos\theta_\mathrm{w} < 0$ and $\Delta P_\mathrm{w} > 0$, creating a capillary barrier that prevents water intrusion. In contrast, DCM instantly wets the UW-LIG surface, implying $\theta_\mathrm{DCM} \approx 0^\circ$ and therefore a negative intrusion pressure. As a result, DCM spontaneously enters and permeates through the laser-drilled openings, while water is blocked. In conclusion, this proof of concept demonstrates selective transport of DCM from water; the same principle may be applicable to other immiscible organic liquids that strongly wet UW-LIG.

Second, UW-LIG was used as a pinned-droplet microreactor platform (Figure \ref{demos}c,d). The high-adhesion wetting state allows aqueous droplets to remain localized and discrete on the UW-LIG surface, thereby limiting droplet spreading and providing spatially confined reaction compartments. This architecture could enable multiple reactions to be spatially organized on a patterned surface. As an initial demonstration of reaction confinement, an aqueous droplet of \SI{0.1}{\mole\per\liter} Iron(III) chloride hexahydrate (FeCl$_3\cdot$6H$_2$O) was first placed on UW-LIG, followed by the addition of \SI{0.65}{\mole\per\liter} sodium hydroxide (NaOH). The reaction remained confined within the pinned droplet and produced Iron(III) hydroxide (Fe(OH)$_3$), demonstrating localized chemical reaction at the UW-LIG interface (Video S6). Compared with conventional bulk reactions, this droplet-based format reduces reagent consumption, minimizes waste, and confines each reaction within an isolated liquid compartment.

Beyond passive reaction confinement, the conductive nature of UW-LIG further enables active control of droplet reactions via localized heating. To demonstrate this capability, we performed a thermally accelerated starch-iodine clock-type reaction \cite{wright2002vitamin} directly on the UW-LIG surface (Figure \ref{demos}e,f). The simplified reaction scheme and chemical basis of the color transition are provided in Supporting Information (Section 14). A \SI{5}{\micro\liter} droplet of Solution A, containing ascorbic acid and starch, was deposited on UW-LIG, followed by a \SI{10}{\micro\liter} droplet of Solution B, containing hydrogen peroxide and iodine. The combined droplet remained pinned on the parahydrophobic UW-LIG surface throughout the reaction. At room temperature, the characteristic blue starch--iodine complex appeared after approximately \SI{10}{\minute}. In contrast, heating the UW-LIG substrate to \SI{70}{\degreeCelsius} reduced the transition time to approximately \SI{1}{\minute}, corresponding to a reduction in transition time by a factor of approximately ten. Together, these demonstrations show that UW-LIG can serve not only as a surface for droplet immobilization, but also as a thermally-driven microreactor platform for controlled low-volume chemical reactions. Its combination of droplet pinning and electrical conductivity may further enable electrically addressable lab-on-surface systems, including evaporation-assisted electrochemical sensing and screening assays.

\section{Conclusions}
\label{Conclusion}

We introduced UW-LIG as a liquid-confined laser-writing strategy for transforming PI into conductive, parahydrophobic graphenic interfaces. Unlike LIG fabrication in air, underwater processing uses water as an active processing medium that modifies the local thermal, chemical, and mass-transport conditions during laser carbonization. This environment produces a distinct island--trench morphology, multiscale surface roughness, and an oxygen-deficient carbon-rich surface, while preserving the porous graphenic character of LIG. SEM, FIB, TEM, Raman spectroscopy, XPS, BET analysis, and surface topography collectively show that UW-LIG is not merely A-LIG fabricated in a different surrounding medium, but a structurally and chemically distinct graphenic surface generated through liquid-confined carbonization.

The resulting UW-LIG surface exhibits a robust parahydrophobic wetting state. This behavior is attributed primarily to the hierarchical roughness and local topographical heterogeneity of the UW-LIG surface, while the oxygen-deficient surface chemistry supports the high WCA. Importantly, the parahydrophobicity is maintained across the investigated processing window, while the electrical response remains tunable through laser parameters. This partial decoupling between wetting robustness and electrical tunability expands the design space of LIG-based functional surfaces beyond the narrow parameter windows typically required for A-LIG wettability engineering.

UW-LIG shows strong wetting durability and long-term ambient stability, retaining its high-adhesion parahydrophobic state after mechanical, thermal, chemical, and storage tests. As proof-of-concept demonstrations, UW-LIG enabled selective liquid transport through a laser-patterned filter and thermally accelerated reactions within pinned droplets, demonstrating its potential as a directly written conductive graphenic interface for localized liquid handling and low-volume chemical processing. While this work focuses on PI as a model LIG precursor, the findings provide a basis for extending liquid-confined laser carbonization to other substrates and processing liquids, with potential applications in sensing and biointerfacial platforms. Beyond wettability engineering, introducing functional precursors into the surrounding liquid could enable in-situ doping or nanoparticle decoration of LIG, integrating synthesis, patterning, and functionalization in a single laser-processing step.

\section{Experimental Section}
\label{Experimental Section}

\subsection {Materials and Fabrication} 

All chemicals were purchased from Sigma-Aldrich (St. Louis, MO, USA) and used as received. PI sheets were purchased from DuPont\texttrademark{} and used as the precursor for LIG fabrication. A 125-$\mu$m-thick PI sheet was used as the precursor for both UW-LIG and A-LIG. All samples were fabricated using a \SI{10.6}{\micro\meter} CO$_2$ laser system (BRM Pro 900, Netherlands), with a maximum power of 100 W. For UW-LIG fabrication, the PI sheet was fixed to a glass Petri dish (\SI{14}{\centi\meter} diameter) using Kapton tape and submerged under a \SI{3}{\milli\meter}-thick layer of DI water prepared using a Milli-Q\textsuperscript{\textregistered} water purification system (Merck KGaA, Darmstadt, Germany). Unless otherwise stated, UW-LIG was fabricated using a laser power of 50\%, scan speed of \SI{100}{\milli\meter\per\second}, line density of 500 lines/inch, PWM frequency of \SI{2}{\kilo\hertz}, defocus distance of \SI{3}{\milli\meter}, and a single-pass strategy. After laser processing, all samples were left to dry in air before further characterization and testing. For comparison, A-LIG was fabricated on PI under ambient air using a laser power of 11\%, scan speed of \SI{100}{\milli\meter\per\second}, line density of 500 lines/inch, PWM frequency of \SI{2}{\kilo\hertz}, zero defocus distance, and a single pass. The higher laser power used for UW-LIG compared with A-LIG compensates for the strong absorption of the \SI{10.6}{\micro\meter} CO\textsubscript{2} laser beam by water. Since underwater lasing generates a transient vapor channel, the effective dose reaching the PI surface is difficult to match exactly; therefore, each medium was optimized independently and compared under its respective optimized conditions.
\subsection{Imaging and Characterization}

\textbf{High-speed imaging:} Bubble dynamics during underwater lasing were visualized using a high-speed camera (Phantom V2511, Vision Research, USA) operated at 10,000 frames per second with a resolution of $1024 \times 800$ pixels. The camera was coupled to a long-distance microscope (Leica Microsystems, Germany) for magnified imaging, while a high-intensity light source (Sumita Optical Glass, Japan) provided back illumination for high-contrast visualization of bubble nucleation, growth, collapse, and ejection.

\textbf{Optical Characterization:} The microstructures of UW-LIG and A-LIG samples were investigated via scanning electron microscopy (SEM) (Teneo, FEI Company, USA) driven by an accelerating voltage of 10 kV and a current of 1.6 nA. For cross-sectional imaging, narrow sample strips were immersed in liquid nitrogen for \SI{30}{\second} and then rapidly fractured using a cooled stainless-steel blade. The fractured samples were mounted vertically on aluminum SEM stubs using double-sided carbon tape. To minimize charging during imaging, all samples were sputter-coated with a \SI{4}{\nano\meter}-thick iridium layer before SEM observation. For TEM, material from the UW-LIG surface was gently scraped and transferred onto a 200-mesh lacey carbon copper grid by lightly touching the grid to the collected powder. TEM imaging was performed using a Talos transmission electron microscope (Thermo Fisher Scientific, USA) operated at an accelerating voltage of \SI{200}{\kilo\volt}. The interlayer spacing was estimated either directly from HRTEM images using the profile tool in Velox software or from fast Fourier transform (FFT) analysis of selected image regions. FIB milling was carried out using a Helios G4 FIB-SEM system (Thermo Fisher Scientific, USA) equipped with a Ga\textsuperscript{+} ion source. 

\textbf{Physical Characterization:} XPS measurements were performed using a Kratos Axis Supra instrument (Kratos Analytical Ltd., United Kingdom) equipped with a monochromatic Al~K$\alpha$ X-ray source ($h\nu = 1486.6~\mathrm{eV}$). The source was operated at a power of \SI{75}{\watt} under ultrahigh-vacuum conditions of approximately $10^{-9}~\mathrm{mbar}$. All spectra were acquired in hybrid mode using electrostatic and magnetic lenses with an aperture slot of $300~\mu\mathrm{m} \times 700~\mu\mathrm{m}$. Survey and high-resolution spectra were collected using fixed analyzer pass energies of \SI{80}{\electronvolt} and \SI{20}{\electronvolt}, respectively. The samples were mounted in floating mode to minimize differential charging during acquisition. The specific surface area and pore-size distribution were measured by N$_2$ adsorption--desorption at \SI{77.3}{\kelvin} using a fully automated physical adsorption analyzer (ASAP 2420, Micromeritics, USA). The BET method was used to calculate the specific surface area from the adsorption isotherm, while the Barrett--Joyner--Halenda (BJH) method was used to determine the pore-size distribution and pore volume. Before measurement, the samples were degassed under vacuum at \SI{300}{\degreeCelsius} for \SI{10}{\hour} to remove adsorbed moisture and contaminants.
 
Surface roughness was measured using a Hirox three-dimensional digital microscope (HRX-02, Hirox, Limonest, France) at \(80\times\) magnification. The areal arithmetic mean height, \(S_a\), was determined from four independently selected regions, each covering an area of \(3.7 \times 2.8~\mathrm{mm}^2\). Raman mapping was performed at room temperature using a WITec Apyron confocal Raman spectrometer (WITec GmbH, Germany) equipped with a 532~nm DPSS laser operated at \SI{2}{\milli\watt}. Scattered light was collected using a Zeiss EC Epiplan-Neofluar DIC 20$\times$/0.5 objective (Carl Zeiss Microscopy GmbH, Germany), dispersed with a 300~grooves~mm$^{-1}$ grating, and detected using a thermoelectrically cooled spectroscopy camera. Raman maps were acquired over an area of $75 \times 150~\mu\mathrm{m}^2$ with a pixel size of $500 \times 500~\mathrm{nm}^2$. The TrueSurface module was used to maintain focus during mapping over the surface topography. Raman mapping data were processed using WITec Project 7.1 software. Cosmic rays were removed, followed by background subtraction and normalization. Raman images were generated by applying spectral filters at the D, G, and 2D peak positions.

\subsection{Testing}

\textbf{Electrical Measurements:} Sheet resistance was measured using a four-point probe station (Cascade Microtech, USA) with a probe spacing of \SI{1}{\milli\meter}. Reported values represent the average of 12 measurements collected from at least three independent samples. Measurements were performed parallel to the laser scanning direction, consistent with the orientation convention established in our previous work~\cite{abdou2026leveraging}. The sheet resistance, $R_\mathrm{s}$, was calculated from the measured resistance, $R$, using:
\begin{equation}
R_\mathrm{s} = \frac{\pi}{\ln(2)} R
\label{eq:sheet_resistance}
\end{equation}
where a geometrical correction factor of $C_\mathrm{f}=1$ was assumed because the probe spacing was much smaller than the lateral dimensions of the measured square patterns ($10 \times 10~\mathrm{mm^2}$).

\textbf{Contact Angle:} WCA measurements were performed at ambient laboratory conditions of \SI{23}{\degreeCelsius} and \SI{50}{\percent} relative humidity using a drop shape analyzer (DSA100-E, KR\"uss, Germany). A \SI{2}{\micro\liter} water droplet was gently brought into contact with the sample surface, and droplet images were recorded using a charge-coupled device (CCD) camera. The WCA was then calculated automatically using the vendor-supplied software (ADVANCE). For each condition, four independent samples were evaluated, and three measurements were recorded on each sample before calculating the average WCA. CAH was determined using the tilting-angle method ~\cite{butt2022contact, nam2022laser}. A \SI{60}{\micro\liter} water droplet was placed on the surface, and the goniometer stage was tilted at a rate of \SI{2}{\degree\per\second} until the droplet was just about to move. The advancing contact angle, $\theta_\mathrm{A}$, and receding contact angle, $\theta_\mathrm{R}$, were measured at this critical state, and CAH was calculated as $\theta_\mathrm{A}-\theta_\mathrm{R}$. 

\textbf{Mechanical Testing}: 
Uniaxial cyclic tensile testing was conducted using a universal testing machine (Instron 5994, Instron, Norwood, MA, USA) at a crosshead displacement rate of 1~mm\,min$^{-1}$.

\textbf{Droplet-based Microreactor Demonstration}: 
For the starch--iodine reaction demonstration, Solution A was prepared by dissolving \SI{0.05}{\gram} of ascorbic acid in \SI{25}{\milli\liter} of DI water. Separately, \SI{0.2}{\gram} of starch was dispersed in \SI{10}{\milli\liter} of boiling DI water. After cooling to room temperature, the starch solution was combined with the ascorbic acid solution to form Solution A. Solution B was prepared by mixing \SI{4}{\milli\liter} of \SI{3}{\percent} hydrogen peroxide, \SI{1.5}{\milli\liter} of Lugol's iodine solution, and \SI{30}{\milli\liter} of deionized water. A \SI{5}{\micro\liter} droplet of Solution A was first deposited on the UW-LIG surface, followed by a \SI{10}{\micro\liter} droplet of Solution B. The moment at which Solution B contacted Solution A was taken as t = 0. The reaction was monitored optically by recording the time required for the initially colorless droplet to develop the characteristic dark blue starch--iodine complex. The experiment was performed at room temperature and on UW-LIG heated to \SI{70}{\degreeCelsius} by applying \SI{10}{\volt} across a \SI{20}{\milli\meter} $\times$ \SI{20}{\milli\meter} UW-LIG square. The surface temperature was monitored using an infrared thermal camera (FLIR E76, Teledyne FLIR, USA) and stabilized before droplet deposition.

\section*{Supporting Information}
\noindent Supporting Information includes additional experimental details and characterization of UW-LIG formation, structure, chemistry, wetting stability, and device demonstrations. Specifically, it contains the high-speed imaging setup, BET pore-structure analysis, FIB cross-sectional analysis, Raman maps, XPS peak fitting, SEM characterization of A-LIG, line-density effects, durability and solvent-resistance tests, long-term stability, reproducibility, qualitative comparison with reported parahydrophobic LIG surfaces on PI, UW-LIG filter fabrication details, and reaction scheme for the iodine clock demonstration.

\section*{Conflict of Interest}
\noindent 
The authors declare no competing financial interests.

\section*{Acknowledgment}
\noindent 
 The work reported in this publication was financially supported by King Abdullah University of Science and Technology (KAUST), Saudi Arabia, under award number BAS/1/1315-01-01.
 
\bibliographystyle{unsrt}  
\bibliography{references}

\clearpage
\section*{Table of Contents}

\begin{center}
    \includegraphics[width=110mm]{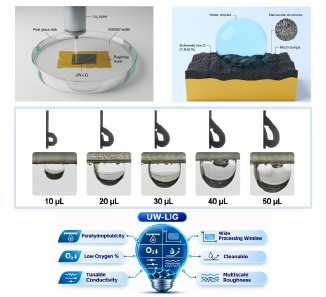}
\end{center}

\noindent
\textbf{ToC Text:}

\noindent Laser writing beneath water transforms polyimide into conductive, oxygen-deficient underwater laser-induced graphene (UW-LIG) with hierarchical roughness and robust parahydrophobicity. Water droplets remain pinned under complete inversion, while sheet resistance remains tunable across a broad processing window. The surface withstands mechanical, thermal, and solvent treatments, enabling reusable droplet-handling and selective liquid-separation interfaces.

\clearpage

\clearpage
\setcounter{section}{0}
\setcounter{table}{0}
\renewcommand{\thetable}{S\arabic{table}}
\setcounter{figure}{0}
\renewcommand{\thefigure}{S\arabic{figure}}

\begin{center}
{\LARGE\bfseries Supporting Information}\\[0.8em]
{\large Water-Mediated Processing Enables Robust Parahydrophobic Laser-Induced Graphene}\\[1.0em]
Alaa M. Abdou, Hassan A. Mahmoud, Moaz Kattoah, Nimer Wehbe,\\
Valentina E. Musteata, Yaping Zhang, Majed A. Alrefae,\\
Sigurdur T. Thoroddsen, and Gilles Lubineau\\[0.6em]
King Abdullah University of Science and Technology (KAUST),\\
Thuwal 23955-6900, Kingdom of Saudi Arabia\\[0.4em]
Corresponding author: Gilles Lubineau, gilles.lubineau@kaust.edu.sa
\end{center}

\newpage
\setcounter{figure}{0}
\renewcommand{\thefigure}{S\arabic{figure}}

\section{High-Speed Imaging Setup for Underwater Laser Writing}

\begin{figure}[H]
    \hspace{2.5cm}
    \includegraphics[width=0.8\linewidth]{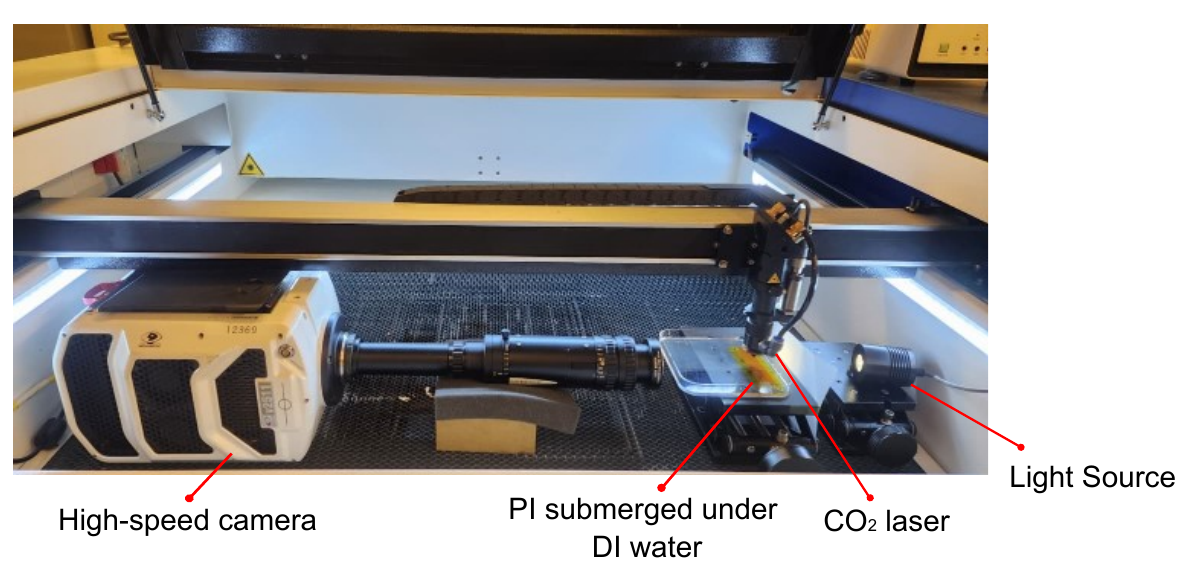}
  \caption{
High-speed imaging setup used to visualize the dynamic formation of underwater laser-induced graphene (UW-LIG). The polyimide (PI) substrate was placed beneath a deionized (DI) water layer and irradiated using a CO$_2$ laser. A high-speed camera coupled to a long-distance microscope was positioned to record the laser--water--PI interaction zone, while an external high-intensity light source provided back illumination for high-contrast visualization of bubble nucleation, growth, collapse, and ejection during underwater laser writing.
}
    \label{Setup}
\end{figure}

\newpage
\section{BET Surface Area and Pore-Size Analysis}

\begin{figure}[H]
    \centering
    \includegraphics[width=1 \linewidth]{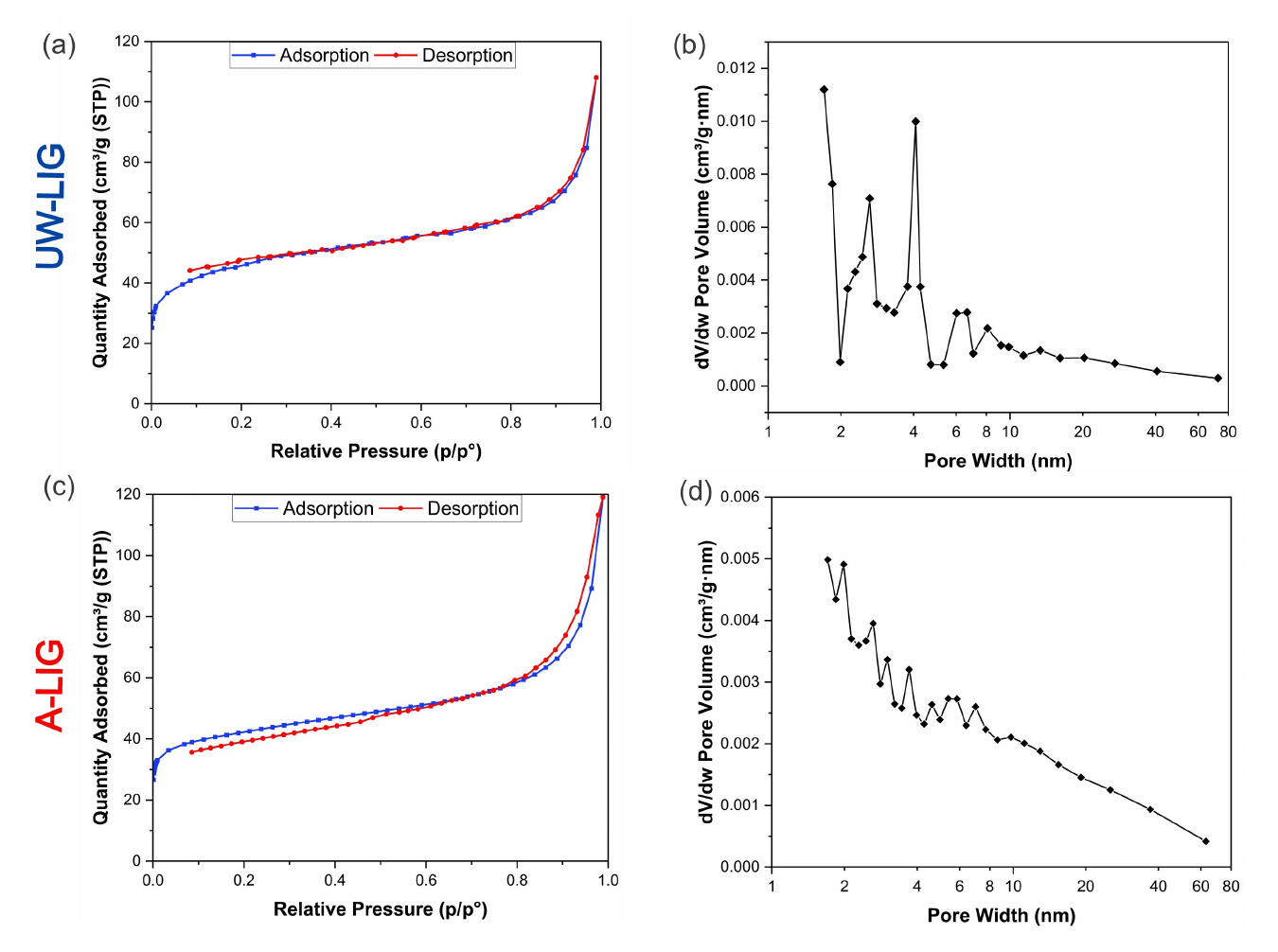}
    \caption{
Nitrogen adsorption--desorption and pore-size analysis of UW-LIG and air-processed LIG (A-LIG). 
\textbf{(a)} Nitrogen adsorption--desorption isotherm of UW-LIG. 
\textbf{(b)} BJH pore-size distribution of UW-LIG.
\textbf{(c)} Nitrogen adsorption--desorption isotherm of A-LIG.
\textbf{(d)} BJH pore-size distribution of A-LIG. 
The results show comparable BET surface areas for UW-LIG and A-LIG, while UW-LIG exhibits a larger mean pore diameter, indicating a shift toward a coarser mesoporous architecture under underwater laser processing.
}
    \label{BET}
\end{figure}

Nitrogen adsorption--desorption analysis was performed to compare the pore structure of UW-LIG and A-LIG (Figure \ref{BET} and Table \ref{tab:bet_pore_summary}). The isotherms can be classified as mixed Type~I(b)/Type~IV(a) with an H3-type hysteresis loop, suggesting a combined micro/mesoporous structure with slit-like mesopores associated with folded or aggregated graphenic sheets. The BET surface area of UW-LIG is $162~\mathrm{m^2~g^{-1}}$, which is close to that of A-LIG, $157~\mathrm{m^2~g^{-1}}$. This indicates that underwater laser processing does not suppress the formation of a high-surface-area porous carbon network. However, the pore-size distribution is modified. UW-LIG shows a lower micropore area of $75~\mathrm{m^2~g^{-1}}$ compared with $96~\mathrm{m^2~g^{-1}}$ for A-LIG, and a slightly lower total pore volume of $0.167~\mathrm{cm^3~g^{-1}}$ compared with $0.185~\mathrm{cm^3~g^{-1}}$ for A-LIG. In contrast, the mean Barrett--Joyner--Halenda (BJH) pore diameter increases from $4.7~\mathrm{nm}$ for A-LIG to $12~\mathrm{nm}$ for UW-LIG, indicating a shift toward a coarser mesoporous structure. 

This coarsening is consistent with the dynamic underwater laser-processing environment. During UW-LIG formation, thermal decomposition of PI and localized water vaporization generate gas and vapor bubbles at the laser--PI interface. The growth, confinement, and collapse or escape of these transient bubbles can perturb the nascent carbon framework and contribute to pore coalescence and the formation of larger mesopores. Meanwhile, rapid heat extraction by the surrounding water quenches the evolving carbon structure, limiting further structural relaxation and preserving the bubble-modified porous architecture. Thus, UW-LIG retains a high overall surface area while redistributing pore volume from smaller micropores to larger mesopores.

\begin{table}[H]
\centering
\caption{Summary of BET and pore-structure results for UW-LIG and A-LIG.}
\label{tab:bet_pore_summary}
\renewcommand{\arraystretch}{1.35}
\begin{tabular}{lcc}
\hline
\multicolumn{3}{c}{\textbf{Results Summary}} \\
\hline
\textbf{Parameter} & \textbf{UW-LIG} & \textbf{A-LIG} \\
\hline
BET Area 
\(\left(\mathrm{m^2/g}\right)\) 
& 162 & 157 \\

Micropore Area 
\(\left(\mathrm{m^2/g}\right)\) 
& 75 & 96 \\

Pore Volume 
\(\left(\mathrm{cm^3/g}\right)\) 
& 0.167 & 0.185 \\

Mean Pore Diameter BJH 
\(\left(\mathrm{nm}\right)\) 
& 12 & 4.7 \\
\hline
\end{tabular}
\end{table}

\newpage
\section{Focused Ion Beam (FIB) Analysis of UW-LIG}

\begin{figure}[H]
    \centering
    \includegraphics[width=1\linewidth]{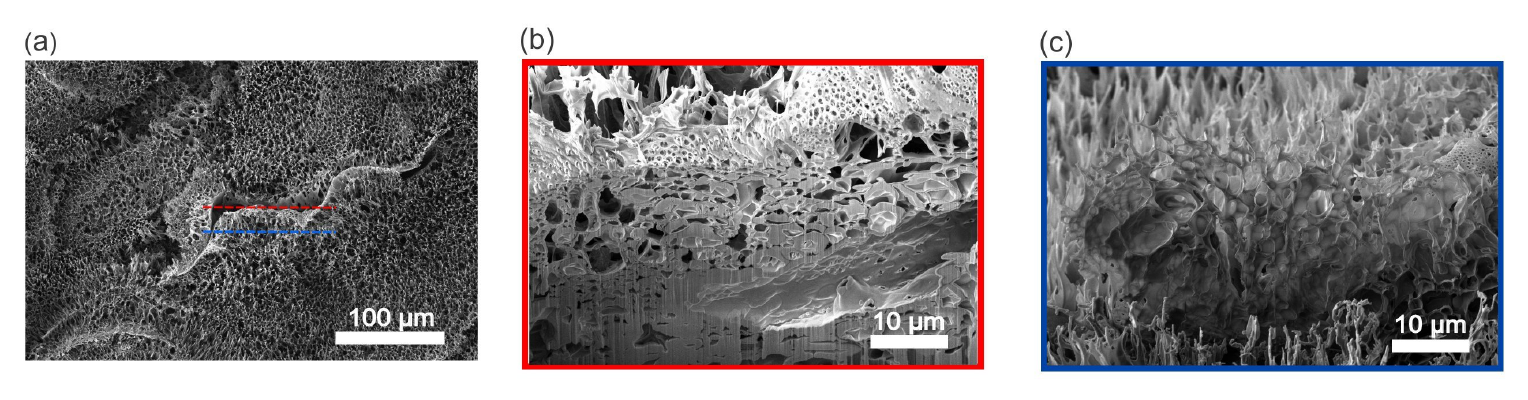}
    \caption{
Focused ion beam (FIB) cross-sectional characterization of UW-LIG. 
\textbf{(a)} Scanning electron microscopy (SEM) image of the UW-LIG surface showing the selected trench-like feature and the two FIB cross-section locations. The red and blue dashed lines indicate sections taken from inside the trench and from the adjacent porous region, respectively. 
\textbf{(b)} FIB cross-section collected inside the trench, revealing a less porous morphology with localized voids.
\textbf{(c)} FIB cross-section collected inside the adjacent porous region, showing a more vertically developed porous carbon architecture with interconnected microvoids and folded graphenic walls. 
The contrast between the two regions demonstrates that the island--trench morphology of UW-LIG is associated with strong local heterogeneity in the subsurface carbon architecture.
}
    \label{FIB}
\end{figure}

\newpage
\section{Spatial Raman Analysis of UW-LIG and A-LIG}

Raman mapping was performed to compare the spatial distribution of graphenic structures in UW-LIG and A-LIG (Figure~S4). Both samples exhibit the characteristic D, G, and 2D Raman bands, confirming the formation of graphenic carbon under both processing conditions. The D and G intensity maps reveal spatial variations in the Raman response across the mapped regions, while the $I_D/I_G$ ratio maps provide insight into local differences in structural disorder. Compared with UW-LIG, A-LIG exhibits a generally lower and more uniform $I_D/I_G$ ratio, whereas UW-LIG shows greater spatial heterogeneity, with localized regions of elevated $I_D/I_G$. 

\begin{figure}[H]
    \centering
    \includegraphics[width=0.8 \linewidth]{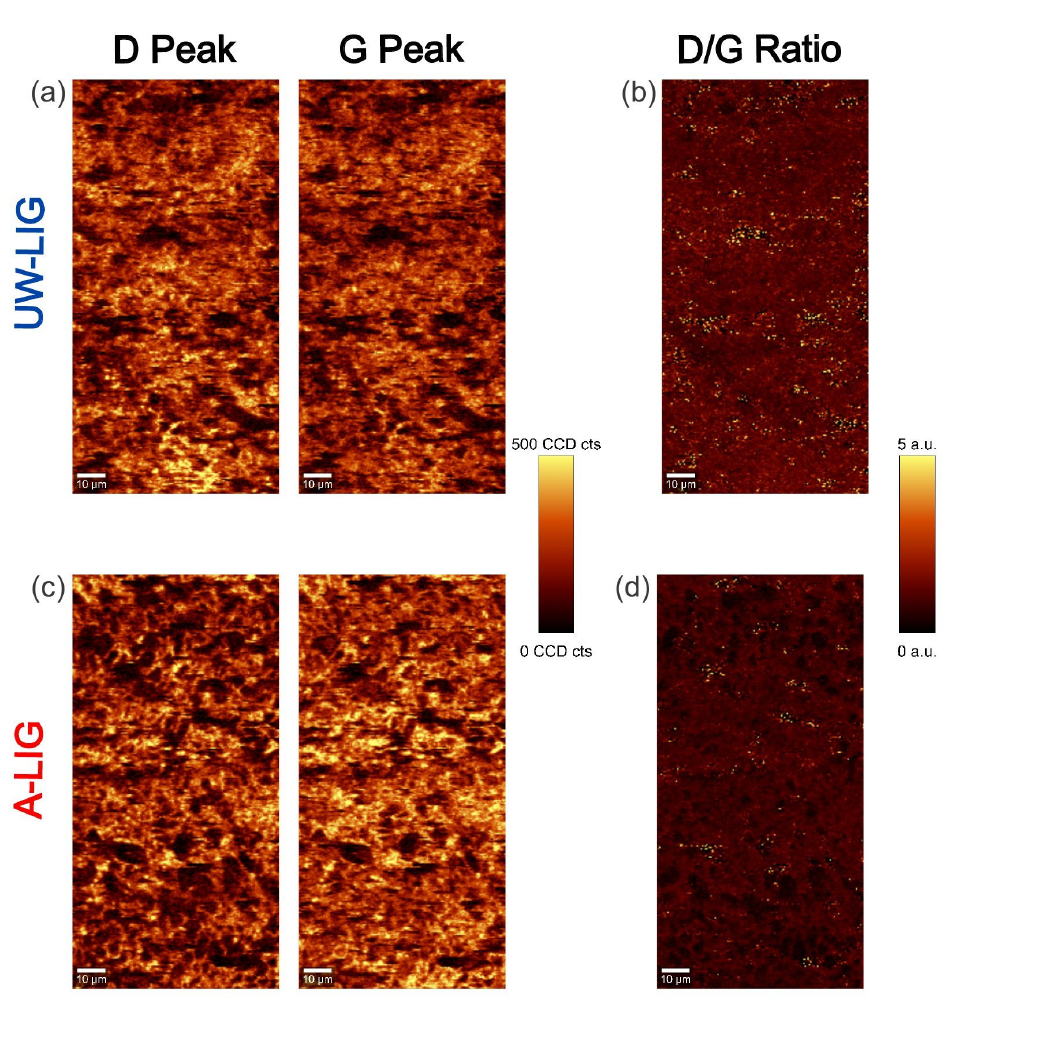}
    \caption{
Spatial Raman mapping of UW-LIG and A-LIG.
\textbf{(a,c)} Raman intensity maps of the D and G bands for UW-LIG and A-LIG, respectively.
\textbf{(b,d)} Corresponding $I_D/I_G$ ratio maps. The ratio maps are displayed using the same color scale for direct comparison.
}
    \label{Raman map}
\end{figure}

\newpage
\section{Surface Chemistry of UW-LIG and A-LIG}

\begin{figure}[H]
    \centering
    \includegraphics[width=1 \linewidth]{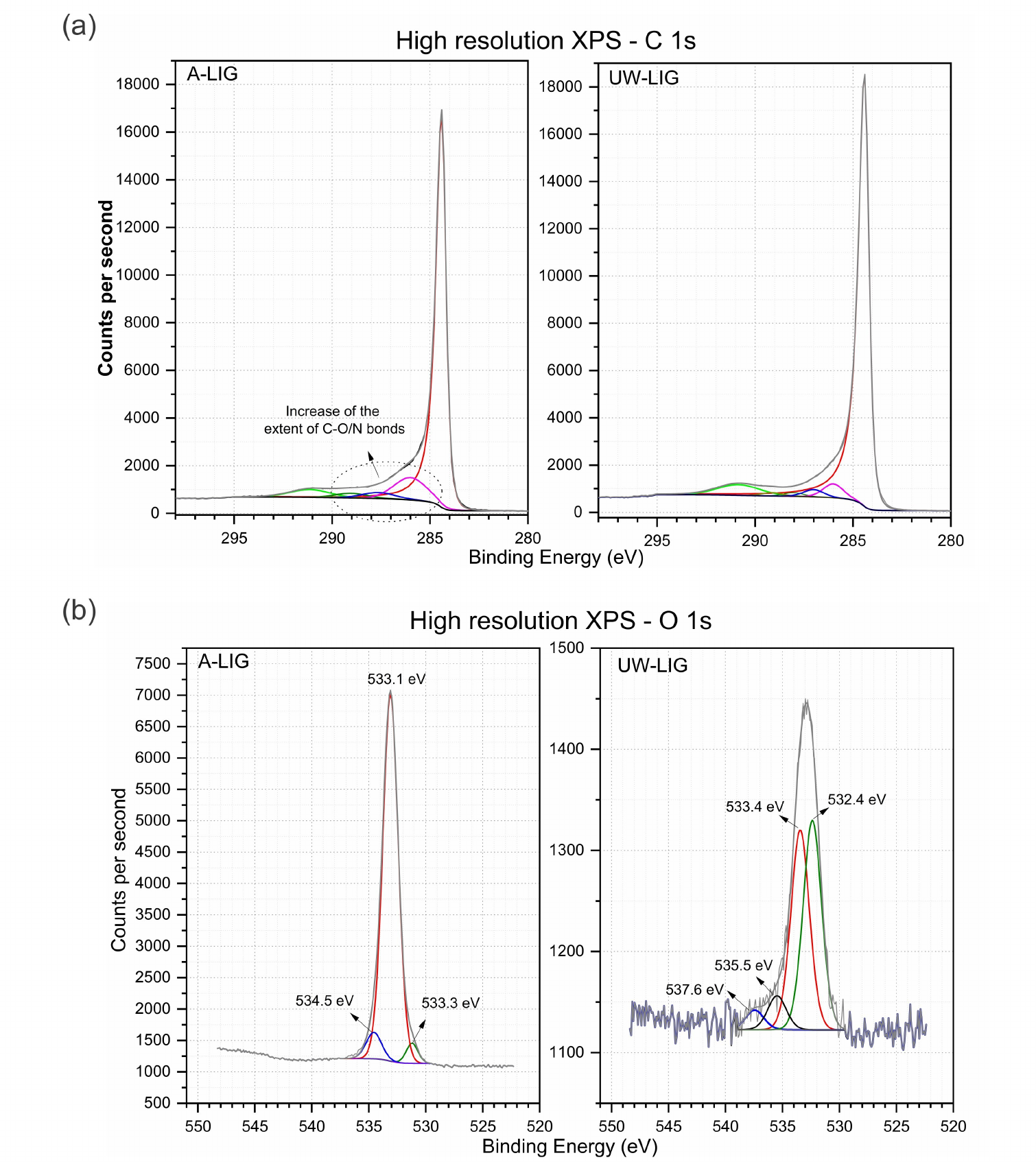}
    \caption{
High-resolution X-ray photoelectron spectroscopy (XPS) spectra of A-LIG and UW-LIG. 
\textbf{(a)} C~1s spectra showing the dominant \textit{sp}\textsuperscript{2} C=C component and weaker oxygen-/nitrogen-containing carbon contributions. 
\textbf{(b)} O~1s spectra showing the reduced oxygen signal in UW-LIG and the different oxygen-related components compared with A-LIG.
}
    \label{peaks}
\end{figure}

\newpage
XPS was used to examine how underwater laser processing modifies the surface chemistry of UW-LIG relative to conventional processing in air. Figure \ref{peaks}a compares the high-resolution C~1s spectra of A-LIG and UW-LIG. In both samples, the C~1s envelope is dominated by an asymmetric peak centered at approximately 284.4~eV, assigned to \textit{sp}\textsuperscript{2} C=C bonding in graphenic carbon domains. Additional lower-intensity components between 286.0 and 289.0~eV are attributed to oxygen-containing carbon species, such as C--O, C=O, and O--C=O, with possible minor contributions from C--N bonding. These oxidized/nitrogenated carbon components are markedly reduced in UW-LIG, consistent with the lower oxygen content obtained from the survey analysis (Table 1 in the main manuscript). In addition to the main \textit{sp}\textsuperscript{2} carbon peak, both samples display a broad shake-up satellite above 290~eV, associated with $\pi \rightarrow \pi^{*}$ transitions in conjugated graphenic systems \cite{SI-estrade2004xps,SI-carvalho2018laser}. This feature is more pronounced for UW-LIG, suggesting stronger $\pi$-electron delocalization and a more graphenic carbon structure.

The O~1s spectra provide further evidence of the different surface chemistries induced by air and underwater laser processing (Figure~\ref{peaks}b). For A-LIG, the O~1s signal is dominated by a peak at approximately 533.1~eV, which accounts for most of the oxygen contribution and is assigned to oxygen-containing surface groups such as carboxyl/ester species and/or adsorbed water. A weaker component at approximately 534.5~eV is attributed to physisorbed water or surface contamination. In contrast, UW-LIG shows two main O~1s components with comparable intensities: a peak at approximately 532.4~eV, assigned to C--O or hydroxyl species, and another at approximately 533.4~eV, associated with carboxyl, adsorbed oxygen, or related oxygen-containing groups. Weak high-binding-energy features appear in the O~1s region of UW-LIG at approximately 535.5 and 537.5~eV. Because these binding energies are higher than those typically assigned to conventional C--O, C=O, or O--C=O species, these features are not assigned to distinct oxygen functionalities. Instead, they are treated as minor high-binding-energy loss/satellite contributions~\cite{SI-tougaard2010energy}.

Overall, the XPS results indicate that underwater laser processing produces a more carbon-rich and oxygen-deficient LIG surface than air processing. These changes are attributed to the liquid-confined processing environment, where the hot carbonization zone is less directly exposed to atmospheric oxygen. The surrounding water layer limits oxygen availability, confines the pyrolysis environment, and rapidly extracts heat from the newly formed carbon network. These effects reduce oxidative functionalization and favor the formation of a more graphenic, $\pi$-delocalized UW-LIG surface.

\begin{table}[htbp]
\centering
\captionsetup{skip=10pt}
\caption{Comparison of the relative C 1s bonding fractions for LIG produced in air and water environments.}
\label{tab:c1s_bonding}
\renewcommand{\arraystretch}{1.3}
\begin{tabular}{ccc}
\toprule
\textbf{Lasing Environment} & \textbf{C--C} & \makecell{\textbf{O-/N-bonded C} \\ \textbf{(C--O / C{=}O / O--C{=}O / C--N)}} \\
\midrule
Air   & 82.4\% & 17.6\% \\
Water & 92.1\% & 7.9\% \\
\bottomrule
\end{tabular}
\end{table}

\newpage
\section{SEM Characterization of A-LIG}

\begin{figure}[H]
    \centering
    \includegraphics[width=1\linewidth]{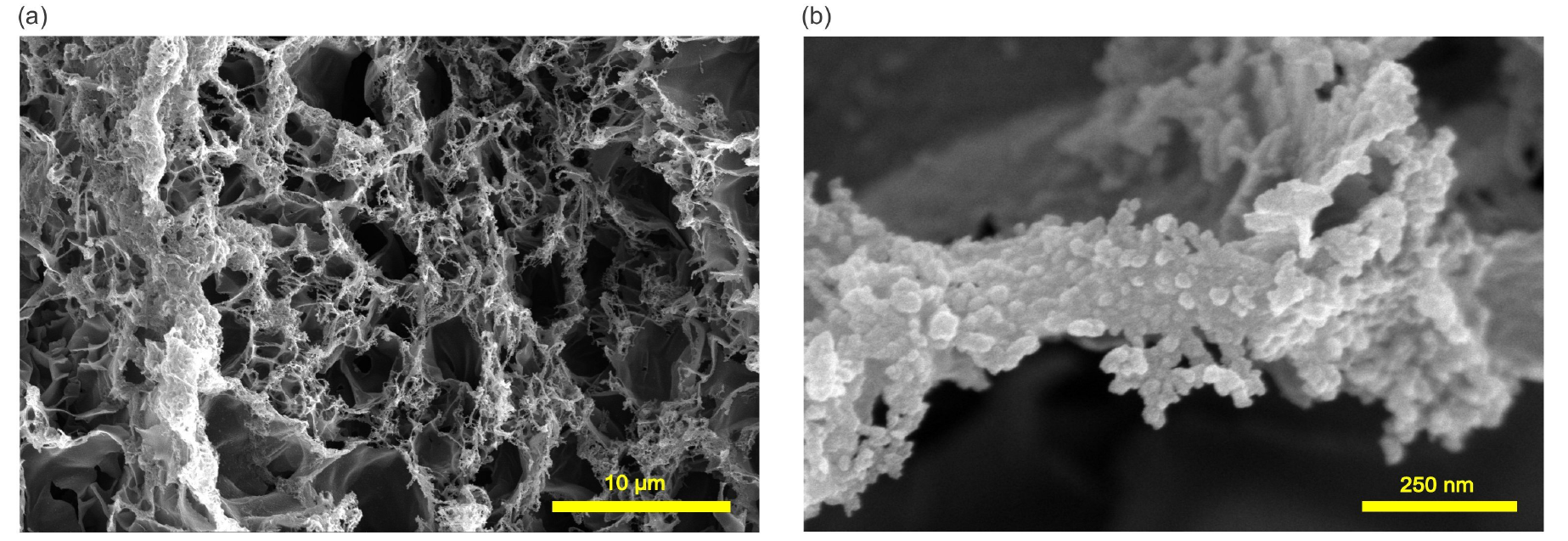}
    \caption{
SEM images of A-LIG.
\textbf{(a)} Low-magnification image showing the porous, interconnected graphenic network with irregular cavities and fibrillar structures.
\textbf{(b)} High-magnification image revealing the nanoscale granular texture decorating the graphenic framework.
}
    \label{SEM A-LIG}
\end{figure}

\newpage
\section{Effect of Line Density on UW-LIG Morphology, Wettability, and Structure}

\begin{figure}[H]
    \centering
    \includegraphics[width=1\linewidth]{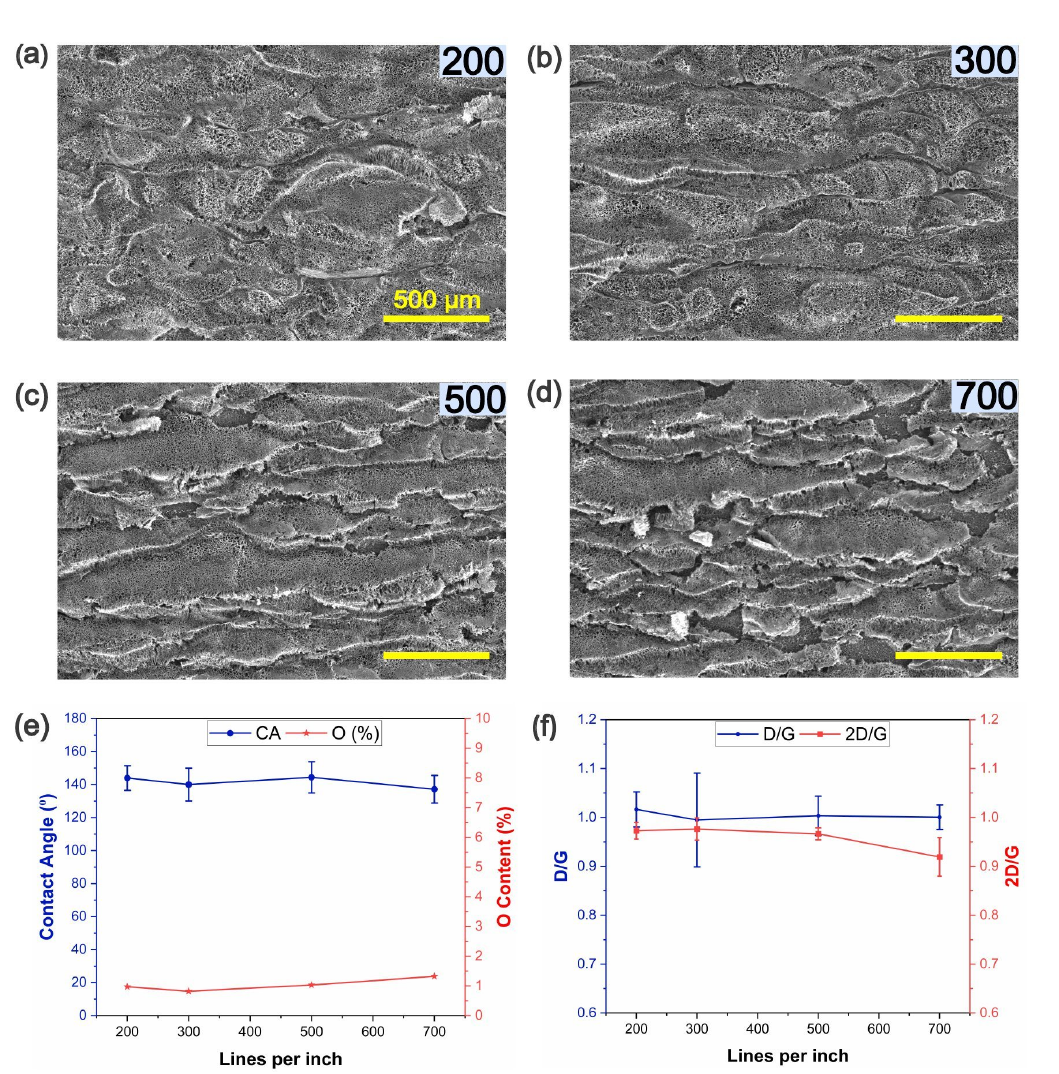}
    \caption{
Effect of line density on the morphology, wettability, surface chemistry, and Raman response of UW-LIG. 
\textbf{(a--d)} SEM images of UW-LIG fabricated at 200, 300, 500, and 700 lines per inch, respectively (scale bar: \SI{500} {\micro\meter}). \textbf{(e)} Apparent water contact angle (WCA) and oxygen content as a function of line density.  
\textbf{(f)} Raman intensity ratios $D/G$ and $2D/G$ as a function of line density. 
}
    \label{DPI}
\end{figure}

The SEM images show that increasing the line density from 200 to 700 lines per inch progressively modifies the lateral organization of the island--trench morphology (Figure \ref{DPI}a--d). At lower line density, the surface contains more separated irregular domains, whereas higher line density produces more elongated and laterally connected features along the scan direction. At the highest line density, repeated overlap and reheating of previously formed carbon may promote local damage or disruption of conductive pathways, consistent with the observed increase in sheet resistance (Figure 4c).

Despite these morphological changes, the WCA remains high, and the oxygen content remains close to $\sim 1~\mathrm{at.\%}$ across the investigated range (Figure \ref{DPI}e). Raman analysis further shows that both the $D/G$ and $2D/G$ ratios remain nearly constant across the investigated line densities, with only a slight reduction in $2D/G$ at 700 lines per inch. (Figure \ref{DPI}f).

\newpage
\section{Durability of UW-LIG Parahydrophobicity}
\begin{figure}[H]
    \centering
    \includegraphics[width=1 \linewidth]{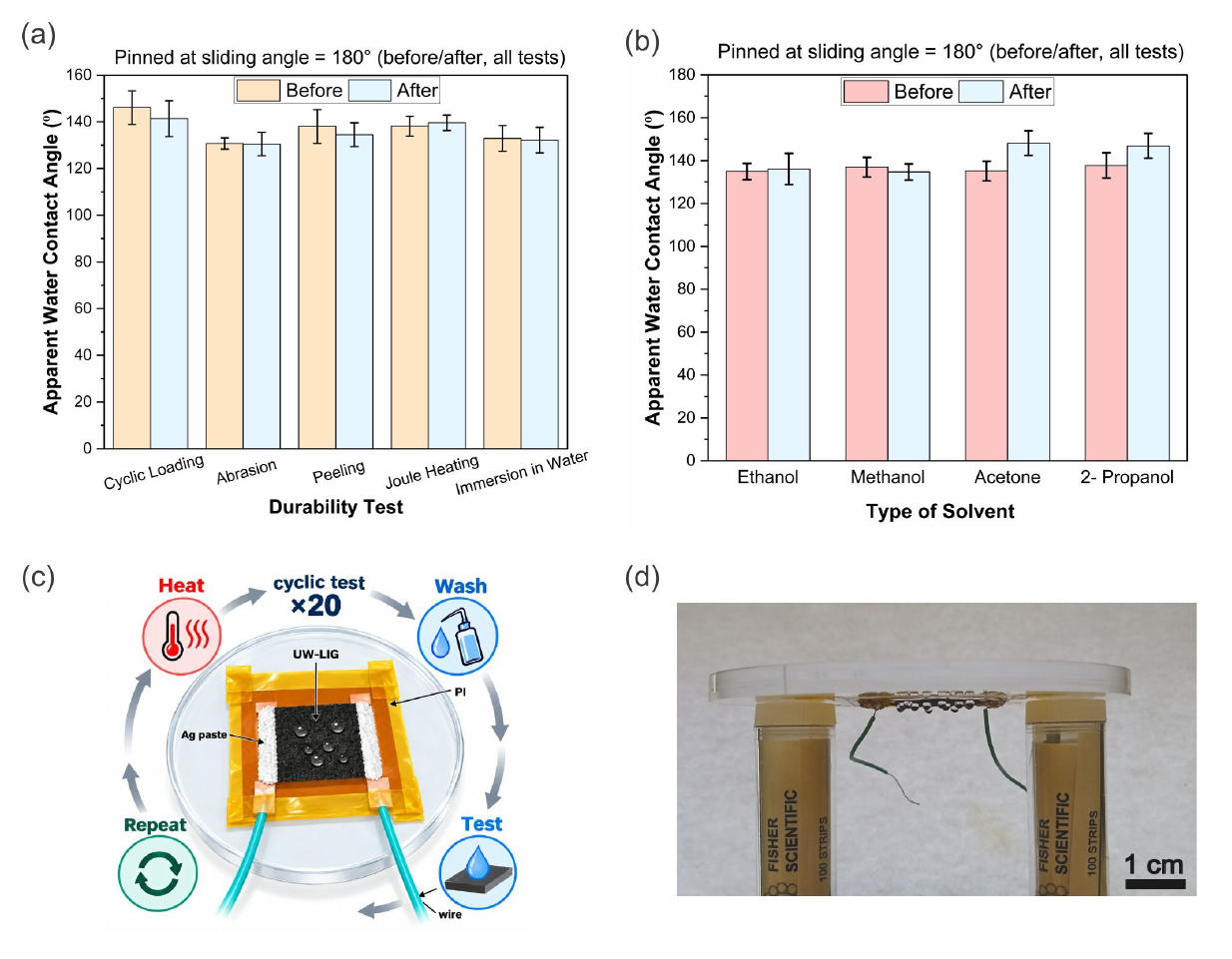}
    \caption{
Durability, solvent-washing resistance, and cyclic operational stability of UW-LIG parahydrophobicity. 
\textbf{(a)} Apparent WCA before and after durability tests, including cyclic tensile loading at 2\% strain for 7000 cycles at 1~mm~min$^{-1}$, abrasion with P80 sandpaper under a 200~g load over 35~mm, Scotch-tape peeling, Joule heating at \SI{150}{\degreeCelsius} for 1~h, and 24~h immersion in distilled water. 
\textbf{(b)} Apparent WCA before and after solvent washing with ethanol, methanol, acetone, and 2-propanol. 
\textbf{(c)} Schematic of the cyclic operational test, consisting of repeated Joule heating at \SI{80}{\degreeCelsius} for 5~min, methanol washing, drying, and droplet-retention (\SI{10}{\micro\liter}) testing for 20 cycles. 
\textbf{(d)} Inverted UW-LIG sample after cyclic testing.
All droplets remained pinned at a sliding angle of $180^\circ$ before and after testing, demonstrating retention of the high-adhesion parahydrophobic wetting state under mechanical, thermal, solvent-washing, and repeated-use conditions.
}
    \label{Durability}
\end{figure}

\newpage
\section{Effect of Methanol Treatment on UW-LIG}

\begin{figure}[H]
    \centering
    \includegraphics[width=1 \linewidth]{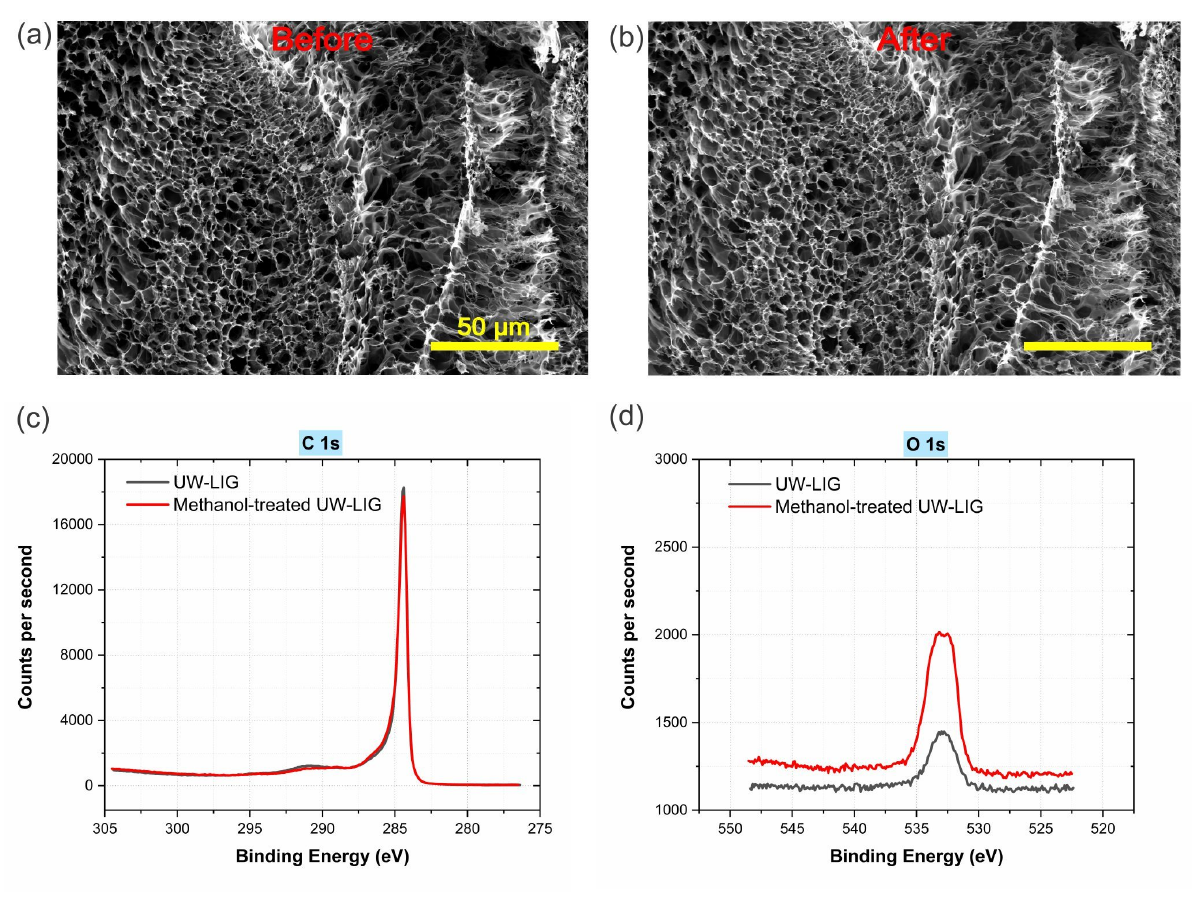}
    \caption{
Effect of methanol treatment on UW-LIG morphology and surface chemistry.
\textbf{(a,b)} SEM images of UW-LIG before and after methanol treatment, respectively, showing that the porous graphenic morphology is largely retained after solvent exposure. 
\textbf{(c,d)} High-resolution XPS C~1s and O~1s spectra of pristine UW-LIG and methanol-treated UW-LIG. 
Methanol treatment slightly increases the oxygen content from 1.6 to 3.74~at.\%, while the surface remains carbon-rich, with carbon content decreasing only from 98.0 to 95.54~at.\%. 
}
    \label{Methanol}
\end{figure}

\begin{table}[htbp]
\centering
\captionsetup{skip=10pt}
\caption{Elemental composition (at.\,\%) of pristine UW-LIG and methanol-treated UW-LIG.}
\label{tab:si_elemental_composition}
\renewcommand{\arraystretch}{1.3}
\begin{tabular}{cccc}
\hline
\textbf{Sample} & \textbf{C} & \textbf{N} & \textbf{O} \\
\hline
UW-LIG   & 98.0 & 0.5 & 1.6 \\
UW-LIG + MeOH & 95.54 & 0.72 & 3.74 \\
\hline
\end{tabular}
\end{table}

\newpage
\section{UW-LIG Aging Stability}
\begin{figure}[H]
    \centering
    \includegraphics[width=1 \linewidth]{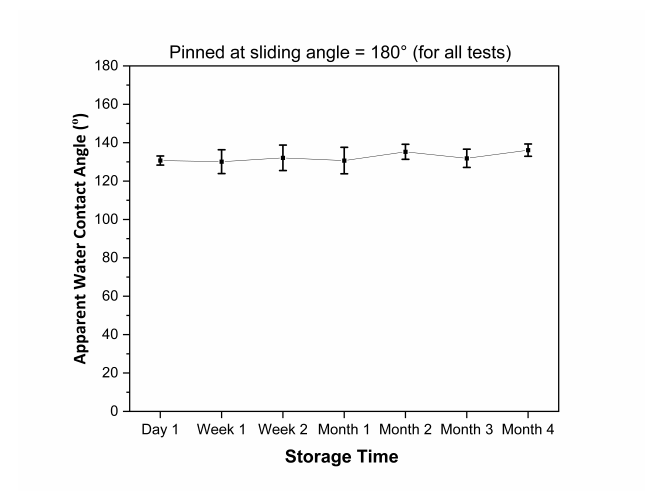}
   \caption{
Aging stability of UW-LIG parahydrophobicity under ambient air storage. All droplets remained pinned after complete inversion, confirming that the high-adhesion parahydrophobic state is preserved over time. 
}
    \label{stability}
\end{figure}

\newpage
\section{Reproducibility of UW-LIG Parahydrophobicity}

\begin{figure}[H]
    \centering
    \includegraphics[width=1\linewidth]{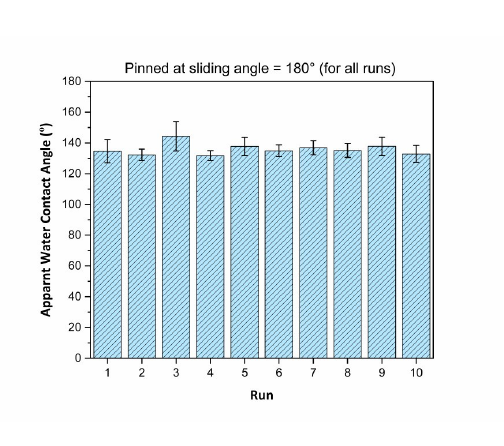}
    \caption{
Reproducibility of the parahydrophobic wetting response of UW-LIG. 
WCA measured over 10 independent runs shows consistently high values, while all droplets remain pinned at a sliding angle of $180^\circ$.
}
    \label{Reproducibility}
\end{figure}

\newpage
\section{Qualitative Performance Comparison with Reported Parahydrophobic LIG Surfaces on PI}
\begin{table}[htbp]
\centering
\normalsize
\renewcommand{\arraystretch}{2}
\setlength{\tabcolsep}{3pt}

\caption{Comparison of UW-LIG with reported parahydrophobic LIG surfaces on PI.}
\label{tab:lig_wetting_comparison}

\begin{threeparttable}

\resizebox{\textwidth}{!}{%
\begin{tabular}{@{}cccccccc@{}}
\toprule

\textbf{Substrate} &
\textbf{Laser system} &
\textbf{Method} &
\textbf{\makecell{Continuous conductive\\LIG area}} &
\textbf{\makecell{Retained droplet\\volume}} &
\textbf{\makecell{Max. apparent\\WCA}} &
\textbf{\makecell{Processing\\robustness}} &
\textbf{Ref.} \\

\midrule

PI &
CO$_2$ laser (10.6~$\mu$m) &
Changing power &
No &
50~$\mu$L &
176$^\circ$ &
No &
Tittle et al. (2018) \cite{SI-tittle2018robust} \\

PI &
CO$_2$ laser (10.6~$\mu$m) &
Changing DPI &
No &
Not demonstrated &
164$^\circ$ &
No &
Nasser et al. (2020) \cite{SI-nasser2020laser} \\

Fluorinated PI &
CO$_2$ laser (10.6~$\mu$m) &
Changing scan-line pitch &
No &
Not demonstrated &
156$^\circ$ &
Yes &
Nam et al. (2022) \cite{SI-nam2022laser} \\

N-doped PI &
CO$_2$ laser (10.6~$\mu$m) &
Changing scan-line pitch &
No &
Not demonstrated &
127$^\circ$ &
Yes &
Nam et al. (2022) \cite{SI-nam2022laser} \\

Fluorinated PI &
UV laser (355~nm) &
Changing number of passes &
Yes &
Not demonstrated &
150$^\circ$ &
No &
Lee et al. (2025) \cite{SI-lee2025rose} \\

PI &
CO$_2$ laser (10.6~$\mu$m) &
Underwater lasing &
Yes &
50~$\mu$L &
145$^\circ$ &
Yes &
This work \\

\bottomrule
\end{tabular}%
}

\vspace{0.3cm}

\begin{tablenotes}
\scriptsize
\item[] WCA values correspond to the maximum reported apparent water contact angle in each study.
\item[] The average WCA of UW-LIG is reported in the main text as $136 \pm 4^\circ$.
\item[] ``Not demonstrated'' indicates that the corresponding property was not explicitly quantified in the cited study.
\end{tablenotes}

\end{threeparttable}
\end{table}

\newpage
\section{UW-LIG Filter Fabrication}

\begin{figure}[H]
    \centering
    \includegraphics[width=1 \linewidth]{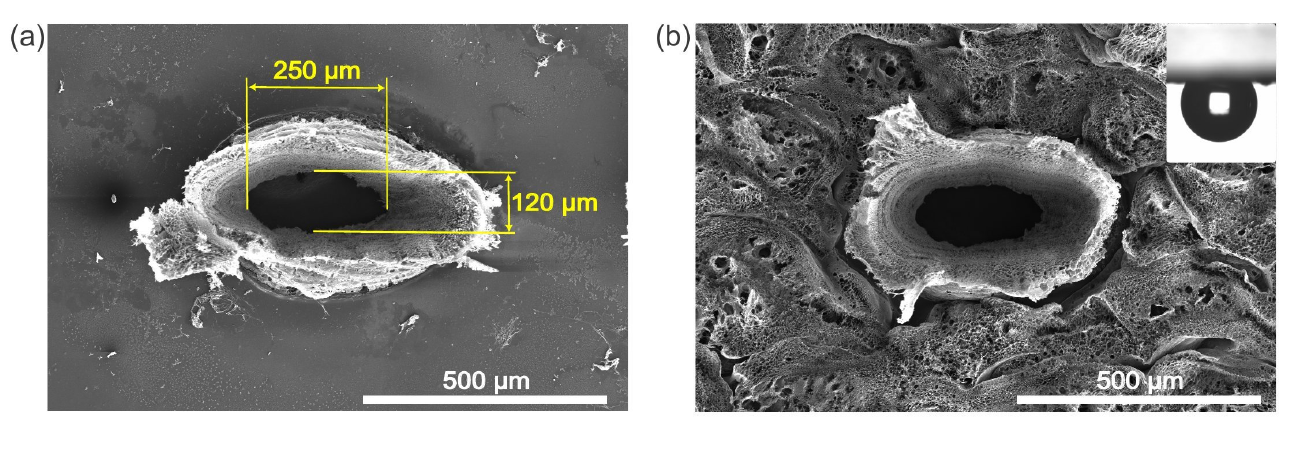}
    \caption{
SEM characterization of laser-drilled holes used for UW-LIG filter fabrication.
\textbf{(a)} Laser-drilled hole in bare PI. 
\textbf{(b)} Laser-drilled hole surrounded by UW-LIG after underwater laser conversion; the inset shows a water droplet pinned on the UW-LIG-coated perforated surface, confirming its parahydrophobic behavior. 
The holes exhibit an elliptical geometry due to laser motion during drilling, with a major diameter of approximately $250~\mu\mathrm{m}$ and a minor diameter of approximately $120~\mu\mathrm{m}$.
}
    \label{filter}
\end{figure}

\begin{table}[ht]
\centering
\caption{Laser-processing parameters used for UW-LIG filter fabrication.}
\label{tab:filter_parameters}
\begin{tabular}{lcc}
\toprule
\textbf{Parameter} & \textbf{Step 1: Hole Drilling} & \textbf{Step 2: UW-LIG Formation} \\
\midrule
Power (\%)              & 15    & 55 \\
Speed (mm s$^{-1}$)    & 100   & 100 \\
Defocus distance, $Z$ (mm) & 0  & 3 \\
Line density (lines/inch)      & 25.4  & 200 \\
PWM frequency (kHz)     & 0.1   & 2 \\
Number of passes        & 7     & 1 \\
Processing environment  & Air   & DI water \\
\bottomrule
\end{tabular}
\end{table}

\newpage
\section{Reaction Scheme for the Starch--iodine Clock-type Droplet Reaction}

The pinned-droplet color transition is based on a starch--iodine clock-type reaction \cite{SI-wright2002vitamin}. Initially, iodine is reduced by ascorbic acid to iodide, suppressing formation of the blue starch--iodine complex:

\begin{equation}
\mathrm{C_6H_8O_6 + I_2 \rightarrow C_6H_6O_6 + 2I^- + 2H^+}
\end{equation}

Hydrogen peroxide subsequently oxidizes iodide back to iodine:

\begin{equation}
\mathrm{H_2O_2 + 2I^- + 2H^+ \rightarrow I_2 + 2H_2O}
\end{equation}

Once the reducing ascorbic acid is depleted, iodine/polyiodide species accumulate and form the characteristic blue complex with starch:

\begin{equation}
\mathrm{I_2/I_3^- + starch \rightarrow starch\text{--}iodine~complex}
\end{equation}

Heating the UW-LIG substrate accelerates the reaction, reducing the time required for the appearance of the blue starch--iodine complex.


\end{document}